\documentclass[10pt,twocolumn,letterpaper]{article}

\usepackage[pagenumbers]{cvpr}

\definecolor{cvprblue}{rgb}{0.21,0.49,0.74}
\usepackage[pagebackref,breaklinks,colorlinks,allcolors=cvprblue]{hyperref}

\newcommand{\ours}{RSE}
\newcommand{\rses}{RSE-S}
\newcommand{\rsem}{RSE-M}
\newcommand{\rsemrl}{RSE}
\newcommand{\eavd}{RSE-D}
\newcommand{\bench}{EAV-Bench}
\newcommand{\qwenemb}{\mbox{Qwen3-VL-Embedding-8B}}

\newcommand{\instr}{\mathcal{I}}
\newcommand{\emb}{\mathbf{e}}
\newcommand{\uniemb}{\mathbf{u}}
\newcommand{\cand}{\mathbf{c}}
\newcommand{\norm}[1]{\mathrm{Norm}\!\left(#1\right)}

\newcommand{\wgt}{\mathbf{w}}
\newcommand{\hroute}{\mathbf{h}^{\mathrm{route}}}

\newcommand{\tagg}[1]{\ensuremath{\langle}\texttt{#1}\ensuremath{\rangle}}

\def\confName{CVPR}
\def\confYear{2027}

\title{RSE: Reasoning-Snapshot Multi-Embedding for\\ E-Commerce Ad Video Representation}

\author{
Jiajun Chen\textsuperscript{1,2}\quad
Congcong Li\textsuperscript{2}\quad
Liang Wu\textsuperscript{2}\quad
Yiman Hu\textsuperscript{2}\\
Jian Xu\textsuperscript{2}\quad
Bo Zheng\textsuperscript{2}\quad
Yangyang Wu\textsuperscript{1}\quad
Xiaoye Miao\textsuperscript{1}\\[3pt]
\textsuperscript{1}Zhejiang University\qquad \textsuperscript{2}Alimama Tech, Taobao \& Tmall Group of Alibaba
}

\begin{document}
\maketitle

\begin{abstract}
E-commerce advertising videos are organized around a selling intent rather than an event narrative,
and their retrieval calls for cross-modal judgments at multiple granularities. This poses two
challenges for multimodal representation learning. The first is a domain gap: the domain
semantics and task forms of e-commerce ad retrieval extend beyond the coverage of
general-purpose video representations. The second is a mismatch between hierarchical ad
understanding and flat representation: understanding progresses from product evidence through
content structure and commercial claim to an overall message, whereas existing
embedders, including reasoning-augmented ones, supervise only the final global vector. To
address both, we construct \textsf{\bench}, a domain-specific retrieval benchmark spanning
four capability axes, nine sub-tasks and eleven dimensions, and propose \textsf{\ours}
(Reasoning-Snapshot Multi-Embedding). \ours{} reads snapshot embeddings at the boundaries of a
structured reasoning chain, gives each direct retrieval supervision, and lets an
instruction-only router merge them into a single retrieval vector. Supervised routed snapshot
training is followed by reward-driven retrieval-reward alignment, which aligns generation with
the representation objective. On \bench{}, \ours{} achieves the best overall performance among
the evaluated systems, exceeding \qwenemb{} in mean R@1 by $45.6\%$ in relative terms. In an
industrial short-video advertising system, it raises search-tag HitRate@5 by $4.6\%$, while online test records $14.3\%$ more clicks on newly added tags.
Code and data will be released upon publication.
\end{abstract}

\section{Introduction}
\label{sec:intro}

\begin{figure}[t]
\centering
\includegraphics[width=\columnwidth]{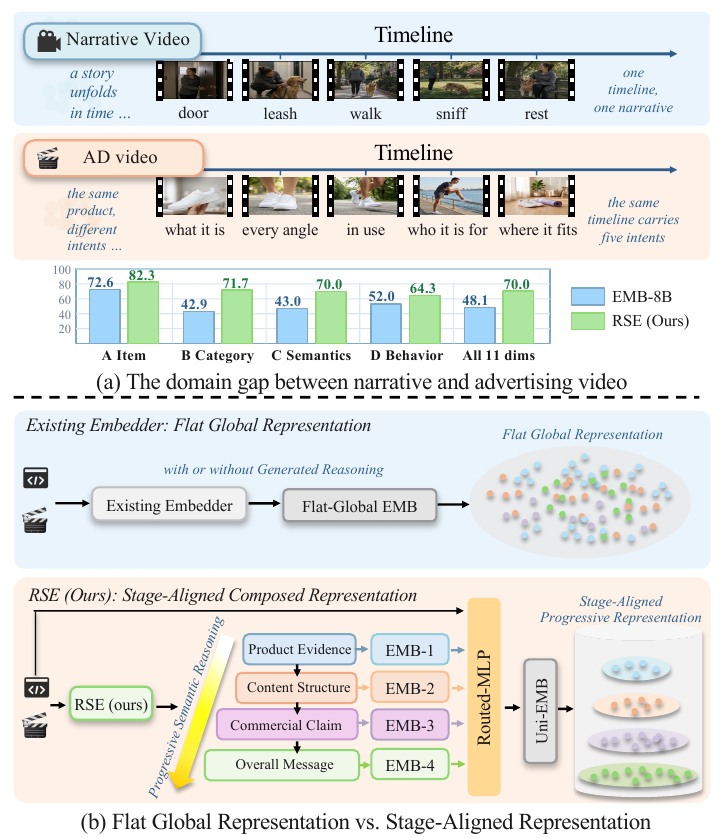}
\vspace*{-0.15in}
\caption{(a) contrasts narrative video with advertising video in what their
frames are organized to convey, and compares \ours{} with
\qwenemb{}~\cite{qwen3vlemb} across the dimensions of \bench. (b) contrasts the
flat global representation of existing embedders with the stage-aligned representation of
\ours{}.}

\label{fig:teaser}
\end{figure}

\begin{table*}[!t]
\centering
\caption{Benchmark comparison. \emph{Video}: includes video modality; \emph{Commerce}: designed for
e-commerce; \emph{Retrieval}: evaluates representations through retrieval. Checks indicate supported
properties; blanks indicate properties outside the benchmark's scope.}
\label{tab:compare}
\small
\setlength{\tabcolsep}{3pt}
\renewcommand{\arraystretch}{1.1}
\begin{tabular*}{\textwidth}{@{\extracolsep{\fill}}lcccccc|c@{}}
\toprule
& MSR-VTT~\cite{msrvtt} & MMEB-V2~\cite{mmebv2} & Product1M~\cite{product1m}
& CommerceMM~\cite{commercemm} & MBE~\cite{moon} & E-VAds~\cite{evads} & \textbf{\bench{} (Ours)} \\
\midrule
Video     & \checkmark & \checkmark & & & & \checkmark & \checkmark \\
Commerce  & & & \checkmark & \checkmark & \checkmark & \checkmark & \checkmark \\
Retrieval & \checkmark & \checkmark & \checkmark & \checkmark & \checkmark & & \checkmark \\
\bottomrule
\end{tabular*}
\end{table*}

Ad-video representation on an e-commerce platform is load-bearing for its advertising system,
supporting search, recommendation, delivery and campaign targeting alike.
E-commerce advertising videos are organized around a selling intent rather than an event narrative.
Unlike general video centered on events and actions, an advertisement typically opens with a
consumer need or pain point, presents the product through close-ups, rotations and
demonstrations, and combines on-screen text, speech and visual comparisons to highlight selling
points and target audiences. E-commerce ad retrieval, in turn, calls for cross-modal judgments
at multiple granularities, from matching a specific product and placing it at different levels
of a category hierarchy to matching shot order, spatial layout and behavioral associations,
with candidates that may be images, text or videos. These tasks share the same video input, yet
require the model to align advertising evidence at varying granularities with candidates across
modalities.

The domain gap shows up directly in retrieval. On \bench{}
(\S\ref{sec:bench}), the benchmark we build for this setting, the general-purpose model \qwenemb{}~\cite{qwen3vlemb} reaches a mean R@1 of $48.10$ against
$70.05$ for \ours{}, and it falls short on every axis and candidate modality alike
(Fig.~\ref{fig:teaser}a). This constitutes the first challenge: the domain semantics and task forms of
e-commerce ad retrieval extend beyond the coverage of general video representations.

The second challenge arises from the representation itself. A video embedding model must
densely encode rich video content into a single vector to support efficient indexing and
retrieval. Understanding an advertisement, however, is progressive: the model first identifies
the product and its visible attributes (\emph{Product Evidence}), then interprets shot order and
spatial layout (\emph{Content Structure}), relates the demonstration to selling points and
target audiences (\emph{Commercial Claim}), and finally states what the clip as a whole
asserts (\emph{Overall Message}). These are semantic levels that rise from concrete evidence
to a whole-clip reading, and different retrieval tasks emphasize different levels: category
matching draws on the product and its attributes, temporal matching on the shot order, and
theme or summary matching on the commercial claim and the overall message. Existing
instruction-conditioned models~\cite{vlm2vec,gme,mmembed} learn this information primarily
through a retrieval objective on the final global vector; reasoning-augmented
methods~\cite{o1embedder,moonv3,umer1} introduce a generation process, yet their semantic
stages still lack a direct retrieval readout and supervision, leaving hierarchical ad
understanding misaligned with a flat global representation (Fig.~\ref{fig:teaser}b). Other
methods retain several representations per item for late
interaction~\cite{colbert,colpali,metaembed}, at a storage and scoring cost that grows with
their number. The second challenge is therefore to bridge this misalignment while keeping one
vector per item.

Benchmarks of general video~\cite{msrvtt,msvd,didemo,mmebv2} cover everyday content, e-commerce
benchmarks cover product image--text alignment~\cite{product1m,commercemm,moon}, and E-VAds
scores ad video through question answering~\cite{evads}; none provides the cross-granularity,
cross-modal retrieval that ad video requires (Tab.~\ref{tab:compare}). To address the first
challenge, we construct \textsf{\bench{}}, built from the operational logs of a short-video
e-commerce advertising platform: $81{,}954$ evaluation queries spanning Item Identity, Category Attribution, Clip
Semantics and Behavioral Association through four capability axes, nine
sub-tasks and eleven dimensions, over video-to-image, video-to-text and video-to-video retrieval.

\begin{figure*}[!t]
\centering
\includegraphics[width=\textwidth]{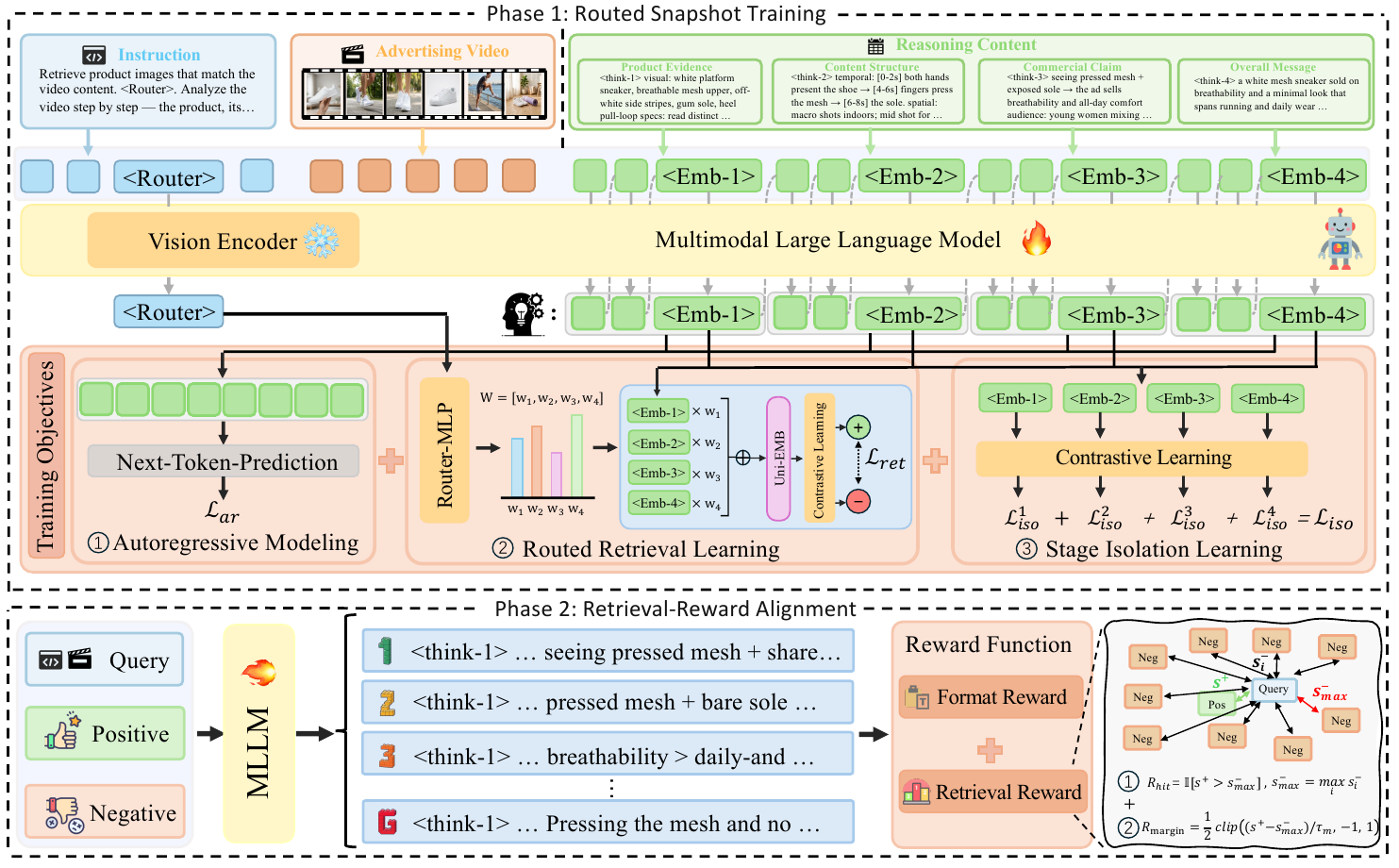}
\caption{Two-phase training of \ours{}. \textbf{Phase 1, routed snapshot training}: a task
instruction and one ad video enter the language model, which is trained against annotated
stage content to write a structured reasoning chain; each stage boundary yields a snapshot
\tagg{Emb-$k$}, and the \tagg{Router} hidden state, read
after the instruction and before any video token, composes the four into Uni-EMB, the vector
the index stores. $\mathcal{L}_{\mathrm{ar}}$,
$\mathcal{L}_{\mathrm{ret}}$ and $\mathcal{L}_{\mathrm{iso}}$ supervise the chain, the
composed vector and each snapshot. \textbf{Phase 2, retrieval-reward alignment}: format and
retrieval rewards score sampled chains, and GRPO optimizes the reasoning policy.}
\label{fig:framework}
\end{figure*}

To address the second challenge, we propose \textsf{\ours}, a framework of \emph{Reasoning-Snapshot
Multi-Embedding} that turns the progressive semantic organization of advertising into
stage-aligned retrieval representations (Fig.~\ref{fig:framework}). 
For a clip, one generation gives
both halves of the object: a structured chain over the four stages above, and a snapshot
embedding read at each stage boundary, which an instruction-only router weights and merges into
one vector, so an index still holds a single vector per item. Training proceeds in two phases.
In phase~1, \emph{routed snapshot training} fits the chain, the snapshots and the router jointly
on annotated retrieval data, under three objectives: autoregressive modeling over the chain,
routed retrieval on the composed vector, and stage isolation. Isolation supervises each snapshot
directly, bypassing the router, so a stage the composition weights down still receives retrieval
gradients. In phase~2, \emph{retrieval-reward alignment} takes the phase-1 model and optimizes
generation with GRPO~\cite{grpo} under verifiable rewards~\cite{rlvr}. The current policy generates each
rollout and embeds it, together with its candidates, under the same weights. A format reward
constrains the chain structure, while hit and margin rewards over positives and negatives
supply retrieval feedback that aligns generation with the representation objective. 

On \bench{}, \ours{} achieves the best overall performance among the evaluated systems, with a
mean R@1 of $70.05$ that exceeds \qwenemb{} by $45.6\%$ in relative terms. Truncated to a $512$-d serving width by Matryoshka representation learning~\cite{mrl}, the same
model is deployed for search-tag retrieval in an industrial short-video advertising system,
where it raises search-tag HitRate@5 by $4.6\%$ in relative terms; in a one-week online test,
the videos it serves under newly added tags draw $14.3\%$ more clicks.

The main contributions are summarized as follows.
\begin{itemize}
\item \textbf{A retrieval benchmark for ad video.} We introduce a domain-specific retrieval
benchmark, \bench{}, for e-commerce ad-video representations, spanning four capability axes,
nine sub-tasks and eleven dimensions.
\item \textbf{Reasoning-snapshot multi-embedding.} \ours{} turns four progressive reasoning
stages into snapshot embeddings under direct retrieval supervision and composes them,
according to the instruction, into one retrieval vector.
\item \textbf{Overall performance and controlled analysis.} \ours{} attains the best overall
performance among systems evaluated on \bench{}; matched ablations analyze gains
from domain supervision, generated reasoning, stage-aligned readout and retrieval-reward
alignment.
\item \textbf{Industrial deployment.} Truncated to a serving budget by Matryoshka
representation learning, \ours{} serves search-tag retrieval in an industrial
short-video advertising system, with gains in both offline HitRate and an online test.
\end{itemize}

\section{Related Work}
\label{sec:related}

\paragraph{Multimodal embedding.}
Contrastive dual encoders align image and text in one shared space~\cite{clip,siglip}, and
MLLM-based embedders extend that space to instruction-conditioned retrieval over image and
text~\cite{vlm2vec,gme,mmembed,e5v}. For video, InternVideo2~\cite{internvideo} and
VideoPrism~\cite{videoprism} learn general representations through large-scale pre-training,
GVE~\cite{gve} adapts an MLLM to video retrieval, and recent systems serve text, image and
video from one space~\cite{qwen3vlemb,wemm}. A second line couples embedding with
generation, jointly within one model~\cite{cafe,vladva,gritlm} or by reading the embedding
from a generated chain~\cite{o1embedder,tte,umer1}: the generated context is embedded along
with the query~\cite{tte}, and reinforcement learning aligns the chain to a verifiable ranking
reward~\cite{umer1,grpo,rlvr}, which Embed-RL~\cite{embedrl} takes from an embedder kept
separate from the reasoner. Multi-vector systems instead retain several representations per
item and interact them at scoring time, at token granularity in
ColBERT~\cite{colbert}, over document images in ColPali~\cite{colpali}, and at aspect
granularity in MetaEmbed~\cite{metaembed}. In all of them, generation may enrich the encoding
context and extra vectors may add matching capacity, but retrieval is still served through a
flat global representation. \ours{} instead reads and directly supervises
snapshots at successive reasoning stages, then composes them into the single
vector the index stores.

\begin{table}[!t]
\centering
\caption{\bench{} task coverage and evaluation scale. V, I and T denote video, image
and text; ``Type'' gives the query and target modality. 
Category attribution retrieval is evaluated at three levels.}

\label{tab:tasks}
\small
\setlength{\tabcolsep}{3pt}
\renewcommand{\arraystretch}{1.05}
\begin{tabular*}{0.96\columnwidth}{@{\extracolsep{\fill}}lcrr@{}}
\toprule
\textbf{Sub-task} & \textbf{Type} & \textbf{\# Queries} & \textbf{\# Candidates} \\
\midrule
\multicolumn{4}{@{}l}{\textbf{A Item Identity}} \\
A-item & V$\to$I & 10{,}844 & 10{,}844 \\
\midrule
\multicolumn{4}{@{}l}{\textbf{B Category Attribution}} \\
B-top / -mid / -leaf & V$\to$T & 4{,}178 & 4{,}178 \\
\midrule
\multicolumn{4}{@{}l}{\textbf{C Clip Semantics}} \\
C-title & V$\to$T & 10{,}371 & 62{,}163 \\
C-summary & V$\to$T & 10{,}367 & 54{,}769 \\
C-temporal & V$\to$T & 10{,}370 & 50{,}227 \\
C-layout & V$\to$T & 10{,}367 & 59{,}627 \\
\midrule
\multicolumn{4}{@{}l}{\textbf{D Behavioral Association}} \\
D-creative & V$\to$V & 5{,}100 & 30{,}056 \\
D-interact & V$\to$I & 10{,}357 & 494{,}057 \\
D-tag & V$\to$T & 10{,}000 & 9{,}909 \\
\bottomrule
\end{tabular*}
\end{table}

\paragraph{E-commerce embedding.}
Pre-training for product retrieval runs from instance-level cross-modal
learning~\cite{product1m} through five modalities~\cite{m5product} and text--image fusion
objectives~\cite{commercemm} to retrievable note embeddings~\cite{notellm,notellm2}.
MOON~\cite{moon} aligns many product views into one MLLM
representation and contributes the MBE benchmark; MOON2.0~\cite{moonv2} relaxes that
alignment to dynamic modality balancing, and MOON3.0~\cite{moonv3} adds attribute reasoning
ahead of the embedding. On the advertising side, E-VAds~\cite{evads} evaluates ad-video
understanding through question answering, and UniNote~\cite{uninote} unifies retrieval and
relevance ranking in a deployed note-search system, refining candidate order with
GRPO~\cite{grpo}. \bench{} combines video modality, the e-commerce domain and representation
retrieval (Tab.~\ref{tab:compare}). Its targets span items, categories, clip descriptions
and behavioral signals, while \ours{} aligns representation with ad semantics via
supervised, instruction-composed stage snapshots.

\section{\bench}
\label{sec:bench}

\bench{} is built from the operational logs and content records of a short-video
e-commerce advertising platform. Videos are linked to product images, category
annotations, creative associations, interaction records and search tags; titles and descriptions
provide textual targets for content retrieval. Each video and retrieval instruction is paired
with a positive target and a task-specific candidate pool, the organization used in
embedding-data construction~\cite{gve,umer1}. Construction combines visual-quality filtering
with semantic screening of positive pairs through off-the-shelf embedding similarities, which
also drops low-quality or predominantly static clips. Temporal reordering, caption
substitution and similarity-based negative sampling provide distractors that differ in the
evidence relevant to each task. Training and evaluation are separated by construction, and
the targets the log does not fix were audited by hand; the split, the exclusion rules
and that audit are given with the construction and negative-sampling details in
\textit{Supplementary Material~A}.

\bench{} contains $81{,}954$ evaluation queries across four capability axes: axis A, 
Item Identity, fixes the depicted item; axis B, Category Attribution, places it in the category hierarchy; 
axis C, Clip Semantics, matches text describing the clip and judges its editing; axis D, 
Behavioral Association, covers sibling creatives, interaction-linked items and search tags. 
These axes give nine sub-tasks and eleven dimensions over three retrieval types---video-to-image, 
video-to-text and video-to-video---with text targets of category names, captions and search tags. 
The category sub-task is scored at top, middle and leaf levels, accounting for two extra dimensions.
Tab.~\ref{tab:tasks} summarizes task coverage, retrieval types, query counts and candidate-pool sizes.

\section{Method}
\label{sec:method}

\subsection{Task Definition}
\label{sec:task}

E-commerce ad video must be retrieved under different stated intents: identifying the
depicted product, assigning it a category, matching the organization of the clip and
selecting its commercial targets are each expressed as a natural-language instruction over
the same video. We formalize a query as a pair $(x_i,\instr_i)$ of a video and an
instruction, with a target $\cand_i^{+}$ in a candidate pool $\mathcal{C}_i$ that is
modality-heterogeneous: the target and the distractors may be product images, text or
videos, so all members are scored against the query on a common scale.

The model represents the query by $\uniemb_i\in\mathbb{R}^{D}$ and each candidate by
$\cand\in\mathbb{R}^{D}$, both $\ell_2$-normalized and compared by cosine similarity, so
retrieval returns
\begin{equation}
c_i^{\ast}=\arg\max_{c\in\mathcal{C}_i}\;\uniemb_i^{\top}\cand .
\label{eq:retrieval}
\end{equation}
The two are computed independently: $\uniemb_i$ sees no candidate, and each $\cand$ sees only
the candidate-side instruction of its task, so one
$\uniemb_i$ serves all of $\mathcal{C}_i$ and one $\cand$ serves every query of that pool.
Retrieval over $\mathcal{C}_i$ is an approximate-nearest-neighbor lookup on these
vectors~\cite{faiss}. Relevance is therefore set by $(x_i,\instr_i)$ jointly, and one
fixed-width $\uniemb_i$ must
serve every instruction issued over the same clip. Over a query set $Q$ we measure retrieval
by Recall@$K$,
\begin{equation}
\operatorname{Recall@}K=\frac{1}{|Q|}\sum_{i\in Q}
\mathbb{I}\!\left[\,\operatorname{rank}(\cand_i^{+},\mathcal{C}_i)\le K\,\right],
\label{eq:recall}
\end{equation}
where $\operatorname{rank}(\cand_i^{+},\mathcal{C}_i)$ is the target's position among the
scores $\uniemb_i^{\top}\cand$ over $\mathcal{C}_i$.

\subsection{Pipeline Overview}
\label{sec:pipeline}

Serving asks for one vector per item and understanding an advertisement proceeds through several
levels. \ours{} answers this while keeping the single-vector interface: it writes a structured
reasoning chain over the four semantic levels, reads a snapshot embedding at each stage
boundary and composes the four into the single retrieval vector the index stores, leaving
candidate-side scoring unchanged. 
Fig.~\ref{fig:framework} lays the two training phases over this design. In \textbf{phase 1,
routed snapshot training},
the chain's four \emph{stage snapshots} are read at the \tagg{Emb-$k$}
slots, and the \emph{instruction-only router} maps the instruction to \emph{composition
weights}, giving the composed $\uniemb_i$, the \emph{Uni-EMB}. In
\textbf{phase 2, retrieval-reward alignment}, the same model is both generator and scorer:
sampled chains are scored by
their retrieval margin under the weights being updated, and GRPO aligns generation with the
representation objective. 
At inference, one chain is
generated per video, its four snapshots read in a single representation pass.

\subsection{Phase 1: Routed Snapshot Training}
\label{sec:objective}

\paragraph{Stage snapshots.}
An advertisement is edited to make a claim about a product, so the evidence a query needs
lies at one of four semantic levels, described in order from concrete
product evidence to an overall message ($N{=}4$). \emph{Product Evidence} fixes what is sold
and its visible attributes, the anchor of every other reading. \emph{Content Structure}
records layout and shot order, which lives in the editing, not in any single frame.
\emph{Commercial Claim} relates the demonstration to the selling points it asserts and the
audience it addresses, the level that separates an advertisement from arbitrary footage of the
same product. \emph{Overall Message} consolidates the three, which is all a generic embedder
retains. Each span opens with \tagg{think-$k$} and closes at the \tagg{Emb-$k$} slot where
stage $k$ is read out; we write $\sigma_k$ for that position. The
activation there is
\begin{equation}
\mathbf{h}_{i,k}=f_\theta^{[-1]}\!\left(\instr_i\,\|\,x_i\,\|\,y_{i,\le\sigma_k}\right),
\qquad k=1,\ldots,N,
\label{eq:readout}
\end{equation}
where $f_\theta$ is the language-model forward function, $y_{i,\le\sigma_k}$ the generated
chain $y_i$ up to position $\sigma_k$, $f_\theta^{[-1]}$ the last-layer state of $f_\theta$
at the final input position so that $\mathbf{h}_{i,k}\in\mathbb{R}^{D}$, and $\|$
denotes concatenation. The normalized snapshot is
\begin{equation}
\emb_{i,k}=\frac{\mathbf{h}_{i,k}}{\lVert\mathbf{h}_{i,k}\rVert_2},
\label{eq:snapshot}
\end{equation}
with $D{=}4096$. Each snapshot is a global stage-level
vector, not the patch or token states of late
interaction~\cite{colpali}, and reading every stage is what makes the representation
stage-aligned (\S\ref{sec:singlemulti}). \textit{Supplementary Material~F} presents detailed case study.

\paragraph{Instruction routing.}
The \tagg{Router} slot ends the instruction, before any video token, so its hidden state
$\hroute_i$ is the router's sole input. The router MLP $g_\phi$ maps $\hroute_i$ to
composition weights over the four stages,
\begin{equation}
\wgt_i=\operatorname{softmax}\!\left(
\frac{g_\phi(\hroute_i)}{\tau_r}\right),
\label{eq:router}
\end{equation}
where $g_\phi$ is GELU-activated from $\mathbb{R}^{D}$ to $\mathbb{R}^{N}$ with parameters
$\phi$ and temperature $\tau_r{=}1.0$. Because $\hroute_i$ precedes every video token, causal
attention confines $\wgt_i$ to the instruction alone, and the retrieval vector is the
resulting composition
\begin{equation}
\uniemb_i=\norm{\sum_{k=1}^{N}w_{i,k}\emb_{i,k}},
\label{eq:unified}
\end{equation}
where $w_{i,k}$ is the $k$-th component of $\wgt_i$ and
$\mathrm{Norm}(\mathbf{v})=\mathbf{v}/\lVert\mathbf{v}\rVert_2$. The LoRA
adapter and the router are trained jointly, without annotated task--stage assignments.

\paragraph{Training objectives.}
Three objectives supervise the chain and its representations. \emph{Autoregressive
modeling} minimizes mean next-token cross-entropy over the supervised assistant-token
positions $\mathcal{T}=\{(i,t)\}$, covering the four stage spans and their closing slots:
\begin{equation}
\mathcal{L}_{\mathrm{ar}}
=-\frac{1}{|\mathcal{T}|}\sum_{(i,t)\in\mathcal{T}}
\log p_\theta(y_{i,t}\mid x_i,\instr_i,y_{i,<t}).
\label{eq:ce}
\end{equation}
\emph{Routed retrieval} aligns the composed vector with its positive. With query and
candidate collections $\{\mathbf{a}_i\}$, $\{\mathbf{b}_c\}$ and scaled similarity
$s(\mathbf{a},\mathbf{b})=\mathbf{a}^{\top}\mathbf{b}/\tau_c$ ($\tau_c{=}0.02$), a batch of
$B$ queries puts the positive $c_i^{+}$, explicit hard negatives and the other in-batch
candidates into $\mathcal{C}_i$, and the contrastive loss is
\begin{equation}
\mathcal{L}_{\mathrm{NCE}}(\mathbf{a},\mathbf{b})
=-\frac{1}{B}\sum_{i=1}^{B}
\log\frac{\exp s(\mathbf{a}_i,\mathbf{b}_{c_i^{+}})}
{\sum_{c\in\mathcal{C}_i}\exp s(\mathbf{a}_i,\mathbf{b}_c)}.
\label{eq:infonce}
\end{equation}
\emph{Stage isolation} applies the same direct retrieval supervision to each snapshot,
bypassing the router:
\begin{equation}
\begin{aligned}
\mathcal{L}_{\mathrm{ret}}
&=\mathcal{L}_{\mathrm{NCE}}(\uniemb,\cand), & 
\mathcal{L}_{\mathrm{iso}}&=\frac{1}{N}\sum_{k=1}^{N}\mathcal{L}_{\mathrm{NCE}}(\emb_k,\cand),
\end{aligned}
\label{eq:aux}
\end{equation}
where $\emb_k$ collects the stage-$k$ snapshots. Stage isolation keeps retrieval gradients
flowing to snapshots with small composition weights, so intermediate evidence reaches the
representation without passing through the router and the composition cannot concentrate on
the Overall Message stage. The joint objective is
\begin{equation}
\mathcal{L}_{\mathrm{\ours}}=\mathcal{L}_{\mathrm{ret}}
+\lambda_{\mathrm{ar}}\mathcal{L}_{\mathrm{ar}}
+\lambda_{\mathrm{iso}}\mathcal{L}_{\mathrm{iso}},
\label{eq:total}
\end{equation}
with $\lambda_{\mathrm{ar}}{=}\lambda_{\mathrm{iso}}{=}0.2$.

\subsection{Phase 2: Retrieval-Reward Alignment}
\label{sec:rl}

\paragraph{Reward function.}
The policy samples $G$ chains per query, and the same model embeds each rollout and its
candidates under the current weights. Let $\widehat{\uniemb}_j$ be the embedding of rollout
$j$, $s_j^{+}=\widehat{\uniemb}_j^{\top}\cand^{+}$ its similarity to the positive,
$s_{j,c}^{-}=\widehat{\uniemb}_j^{\top}\cand_c^{-}$ the similarities to the negatives,
$s_j^{\max}=\max_c s_{j,c}^{-}$ the hardest negative and
$\Delta_j=s_j^{+}-s_j^{\max}$ the retrieval margin. The reward pairs a format with a
retrieval term, $r_j=R_{\mathrm{fmt}}(j)+R_{\mathrm{hit}}(j)+R_{\mathrm{margin}}(j)$, the
format term summing two indicators,
\begin{equation}
R_{\mathrm{fmt}}(j)=0.1\bigl(c_{\mathrm{tag},j}+c_{\mathrm{stop},j}\bigr),
\label{eq:fmt}
\end{equation}
with $c_{\mathrm{tag}}$ set by all four stage tags being well formed and $c_{\mathrm{stop}}$
by termination without substantive trailing text, so $R_{\mathrm{fmt}}\in[0,0.2]$; the
retrieval reward splits into hit and margin terms,
\begin{equation}
\begin{aligned}
R_{\mathrm{hit}}(j)&=\mathbb{I}[\Delta_j>0],\\
R_{\mathrm{margin}}(j)&=\frac{1}{2}\operatorname{clip}\!\left(\frac{\Delta_j}{\tau_m},-1,1\right),
\end{aligned}
\label{eq:retr}
\end{equation}
with $\tau_m>0$, so their sum lies in $[-0.5,1.5]$. The hit term rewards ranking the positive
above its hardest negative, and outside the clipped region the margin term grades rollouts
that share the same hit outcome. Neither a learned reward model nor preference annotation is
required.

\paragraph{Policy optimization.}
Rewards are standardized within the rollout group, $A_j=(r_j-\bar r)/(\sigma_r+\delta)$,
with $\bar r$ and $\sigma_r$ the group mean and standard deviation and $\delta>0$ for
stability. Let $\rho_{j,t}$ be the current-to-sampling probability ratio at token $t$,
$\bar{\rho}_{j,t}=\operatorname{clip}(\rho_{j,t},1-\epsilon,1+\epsilon)$ its clipped
counterpart and $D_{j,t}$ the KL divergence~\cite{kl} to the frozen reference. For rollout
length $T_j$, GRPO~\cite{grpo} maximizes
\begin{equation}
\begin{aligned}
\mathcal{J}(\theta)
&=\mathbb{E}\!\left[\frac{1}{G}\sum_{j=1}^{G}\frac{1}{T_j}
\sum_{t=1}^{T_j}\ell_{j,t}\right],\\
\ell_{j,t}
&=\min\{\rho_{j,t}A_j,\,\bar{\rho}_{j,t}A_j\}-\beta D_{j,t},
\end{aligned}
\label{eq:grpo}
\end{equation}
where $\beta$ weights the KL penalty and the expectation is over queries and rollouts drawn
from the sampling policy.

\subsection{Matryoshka Truncation}
\label{sec:mrlsupport}

An ad-video system re-indexes its inventory as the catalogue turns over, and both the vectors
an index stores and the cost of scoring against it grow with the width of $\uniemb_i$.
Truncation is therefore a serving requirement rather than an afterthought, and \ours{} is
trained to stay valid under it rather than only at $D$: following
Matryoshka representation learning~\cite{mrl}, a prefix of width $d\le D$ keeps the leading
$d$ coordinates and renormalizes them, so retrieval scores
\begin{equation}
s_d(\mathbf{a},\mathbf{b})=(\mathbf{a}^{(d)})^{\top}\mathbf{b}^{(d)}/\tau_c ,
\label{eq:prefix}
\end{equation}
where $\mathbf{a}^{(d)}$ and $\mathbf{b}^{(d)}$ are the renormalized width-$d$ prefixes of
$\mathbf{a}$ and $\mathbf{b}$. Renormalization makes the widths commensurable: every
$\mathbf{a}^{(d)}$ lies on the unit
sphere, so $d{=}D$ recovers the cosine ranking that defines the task and any shorter $d$ is
the same geometry on a coordinate subspace, with no calibration between operating points.
Evaluating
$\mathcal{L}_{\mathrm{NCE}}$ on the prefix pair gives $\mathcal{L}_{\mathrm{NCE}}^{(d)}$, and
each retrieval term of \S\ref{sec:objective} becomes its average over the width set
$\mathcal{M}=\{512,4096\}$, so one encoder serves both widths. 

\section{Experiments}
\label{sec:experiments}

\begin{table*}[!t]
\centering
\caption{Recall@$K$ (\%) on \bench{} at the full dimension of each model. AVG averages eleven
dimensions. Best and second best per metric are \textbf{bold} and \underline{underlined}.
\eavd{} is the discriminative control: the same backbone and corpus trained with InfoNCE alone.}
\label{tab:main}
\footnotesize
\setlength{\tabcolsep}{2pt}
\renewcommand{\arraystretch}{1.08}
\begin{tabular*}{\textwidth}{@{\extracolsep{\fill}}l rrr@{\hspace{12pt}}rrr@{\hspace{12pt}}rrr@{\hspace{12pt}}rrr@{\hspace{12pt}}rrr@{\hspace{12pt}}rrr@{}}
\toprule
& \multicolumn{3}{c}{GVE-7B} & \multicolumn{3}{c}{UME-R1-7B} & \multicolumn{3}{c}{EMB-8B} & \multicolumn{3}{c}{WeMM-9B} & \multicolumn{3}{c}{\eavd{} (Ours)} & \multicolumn{3}{c}{\rsemrl{} (Ours)} \\
\cmidrule(lr){2-4} \cmidrule(lr){5-7} \cmidrule(lr){8-10} \cmidrule(lr){11-13} \cmidrule(lr){14-16} \cmidrule(lr){17-19}
\textit{Backbone} & \multicolumn{3}{c}{\textit{Qwen2.5-VL-7B}} & \multicolumn{3}{c}{\textit{Qwen2-VL-7B}} & \multicolumn{3}{c}{\textit{Qwen3-VL-8B}} & \multicolumn{3}{c}{\textit{Qwen3.5-9B}} & \multicolumn{3}{c}{\textit{Qwen3-VL-8B}} & \multicolumn{3}{c}{\textit{Qwen3-VL-8B}} \\
\addlinespace[2pt]
\midrule
Dim. & R@1 & R@5 & R@10 & R@1 & R@5 & R@10 & R@1 & R@5 & R@10 & R@1 & R@5 & R@10 & R@1 & R@5 & R@10 & R@1 & R@5 & R@10 \\
\midrule
A-item & 26.18 & 47.27 & 55.92 & 53.81 & 78.57 & 85.70 & 72.59 & 90.62 & 94.18 & 76.91 & 93.06 & 96.10 & \underline{81.98} & \underline{95.51} & \underline{97.57} & \textbf{82.28} & \textbf{95.85} & \textbf{97.87} \\
B-top & 8.75 & 10.73 & 12.25 & 70.22 & 93.54 & 96.96 & 64.24 & 95.12 & 98.44 & 72.95 & 97.44 & 99.26 & \underline{88.32} & \underline{99.40} & \underline{99.86} & \textbf{88.85} & \textbf{99.55} & \textbf{99.88} \\
B-mid & 5.45 & 8.06 & 8.67 & 36.62 & 70.36 & 81.72 & 41.61 & 76.91 & 87.98 & 51.74 & 84.78 & 93.11 & \underline{72.15} & \underline{96.38} & \underline{98.64} & \textbf{73.74} & \textbf{96.83} & \textbf{99.10} \\
B-leaf & 2.96 & 4.34 & 4.72 & 22.61 & 51.65 & 65.28 & 22.91 & 54.05 & 69.84 & 36.27 & 72.23 & 84.10 & \underline{51.74} & \underline{84.65} & \underline{92.32} & \textbf{52.53} & \textbf{85.39} & \textbf{92.79} \\
C-title & 20.03 & 42.99 & 52.70 & 51.16 & 79.66 & 87.12 & 58.23 & 85.16 & 91.33 & \textbf{78.05} & \textbf{96.15} & \textbf{98.33} & 64.88 & 89.55 & 94.60 & \underline{72.29} & \underline{93.14} & \underline{96.72} \\
C-summary & 23.06 & 59.07 & 70.25 & 46.83 & 89.72 & 95.11 & 50.13 & 92.80 & 96.99 & \underline{69.54} & \textbf{99.47} & \textbf{99.95} & 68.72 & 95.75 & 98.41 & \textbf{73.35} & \underline{96.95} & \underline{98.77} \\
C-temporal & 23.67 & 56.88 & 67.26 & 44.28 & 90.36 & 94.81 & 46.59 & 89.53 & 94.73 & 47.86 & \textbf{98.71} & \textbf{99.76} & \underline{73.11} & 96.43 & 98.51 & \textbf{82.97} & \underline{98.54} & \underline{99.52} \\
C-layout & 8.20 & 35.89 & 46.30 & 12.44 & 47.64 & 59.54 & 16.89 & 67.98 & 78.63 & 30.00 & \textbf{84.86} & \textbf{91.51} & \underline{45.55} & 79.70 & 86.76 & \textbf{51.55} & \underline{84.54} & \underline{90.39} \\
D-creative & 29.04 & 42.65 & 48.20 & 52.38 & 69.31 & 74.07 & 64.10 & 79.35 & 84.00 & 74.51 & 87.43 & 90.53 & \underline{78.73} & \underline{90.37} & \underline{92.98} & \textbf{79.63} & \textbf{91.18} & \textbf{93.51} \\
D-interact & 32.29 & 53.17 & 61.17 & 24.86 & 43.30 & 51.42 & 40.33 & 65.73 & 74.53 & 43.43 & 68.86 & 77.45 & \underline{47.88} & \underline{73.81} & \underline{81.48} & \textbf{48.37} & \textbf{74.54} & \textbf{82.31} \\
D-tag & 12.57 & 30.80 & 41.10 & 46.42 & 77.01 & 85.58 & 51.48 & 81.71 & 89.15 & 63.86 & 92.76 & \textbf{97.18} & \underline{64.29} & \underline{92.92} & \underline{96.96} & \textbf{64.99} & \textbf{93.00} & \textbf{97.18} \\
\midrule
\textbf{AVG} & 17.47 & 35.62 & 42.59 & 41.97 & 71.92 & 79.76 & 48.10 & 79.91 & 87.25 & 58.65 & 88.70 & 93.39 & \underline{67.03} & \underline{90.41} & \underline{94.37} & \textbf{70.05} & \textbf{91.77} & \textbf{95.28} \\
\bottomrule
\end{tabular*}
\end{table*}

\subsection{Setup}
\label{sec:setup}

\textbf{Training.} 
The backbone is Qwen3-VL-8B-Instruct~\cite{qwen3vl}, adapted by LoRA (rank 16,
$\alpha$ 32) on the attention and MLP projections of the language model
only: the vision encoder, its merger and all base weights stay frozen in both
phases. Training is bf16 with flash-attention and runs on 32 PPU accelerators,
each with 98 GB of memory. Phase 1
trains one epoch at $10^{-4}$ with a batch of 384 under ZeRO-2 with padding-free
batching; phase 2 uses
$10^{-5}$, $G{=}8$ rollouts, KL
coefficient $4{\times}10^{-2}$ and a 1024-token response budget. Training sees $6$ frames at $512$
visual tokens per frame; the \bench{} numbers are produced at inference over $64$ frames
at $768$ tokens.\\
\textbf{Evaluation.}
All systems are scored on the same candidate pool by the same ranking and Recall@$K$ computation, so the comparison 
reflects the vectors rather than a task-specific scorer. Tab.~\ref{tab:main} gives
R@1, R@5 and R@10, and \textit{Supplementary Material~B} adds R@20, R@50 and
MRR, the mean reciprocal rank of the first correct target, per dimension at both
widths. Unless stated otherwise, we report the full $4096$-d vector.\\
\textbf{Baselines.}
We evaluate four open-source models here, each scored zero-shot with the same instruction \ours{} receives: GVE-7B~\cite{gve} as the narrative-video representative, UME-R1-7B~\cite{umer1} as the reasoning-augmented one, and two multimodal embedding models of comparable size, \qwenemb{}~\cite{qwen3vlemb} and WeMM-Embedding-9B~\cite{wemm}, shortened to EMB-8B and WeMM-9B in the tables. The last two columns of Tab.~\ref{tab:main} are ours: \eavd{} shares \ours{}'s data, backbone and budget but is trained with discriminative InfoNCE alone, carrying no generation branch, so it anchors the same-data chain of Tab.~\ref{tab:spine}.

\subsection{Main Results}
\label{sec:main}

Against the four zero-shot systems of \S\ref{sec:setup} and the discriminative control
\eavd{}, trained on the same corpus, \rsemrl{} gives the best overall result on \bench{}
(Tab.~\ref{tab:main}): a mean R@1 of $70.05$, $45.6\%$ above EMB-8B, $19.4\%$ above WeMM-9B
and $66.9\%$ above the reasoning-augmented UME-R1-7B in relative terms, and first rank at
R@1 on ten of the eleven dimensions; the ordering
holds at depth, by $8.02$ and $1.89$ mean points at R@10. Against \eavd{}, which shares its corpus, backbone and budget, the
routed-snapshot pipeline adds $3.02$ points: domain supervision accounts for most of the
distance to the external systems, and the pipeline supplies what the corpus cannot, a
task-addressable readout worth $6.98$ points on axis C against less than one elsewhere.

The one dimension neither configuration leads is C-title, whose candidates are product text.
We attribute this to the encoder behind those candidates, not the embedding structure:
WeMM-9B runs on Qwen3.5-9B, a generation newer and a billion parameters larger than our
Qwen3-VL-8B and supervised on titles itself, so \rsemrl{} recovers more than half of the deficit \eavd{} leaves
there without closing it. \textit{Supplementary Material~B} reports additional results that further demonstrate the superiority of RSE.
\begin{table}[t]
\centering
\caption{Results of the ablation study. Mean R@1 (\%) for domain-trained configurations. Differences are relative to
the preceding row, computed before rounding the mean. 
}
\label{tab:spine}
\footnotesize
\setlength{\tabcolsep}{3.5pt}
\begin{tabular*}{\columnwidth}{@{\extracolsep{\fill}}llcccc@{}}
\toprule
Config. & Change & AVG@4096 & $\Delta$ & AVG@512 & $\Delta$ \\
\midrule
\eavd    & ---      & 67.03 & ---     & 65.72 & ---     \\
\rses    & $+$CoT   & 68.68 & $+1.65$ & 67.12 & $+1.40$ \\
\rsem    & $+$snaps & 69.91 & $+1.23$ & 68.13 & $+1.01$ \\
\rsemrl  & $+$GRPO  & \textbf{70.05} & $+0.14$ & \textbf{68.30} & $+0.17$ \\
\bottomrule
\end{tabular*}

\end{table}

\subsection{Matryoshka Representation Learning}
\label{sec:mrl}

\begin{figure}[t]
\centering
\includegraphics[width=\columnwidth]{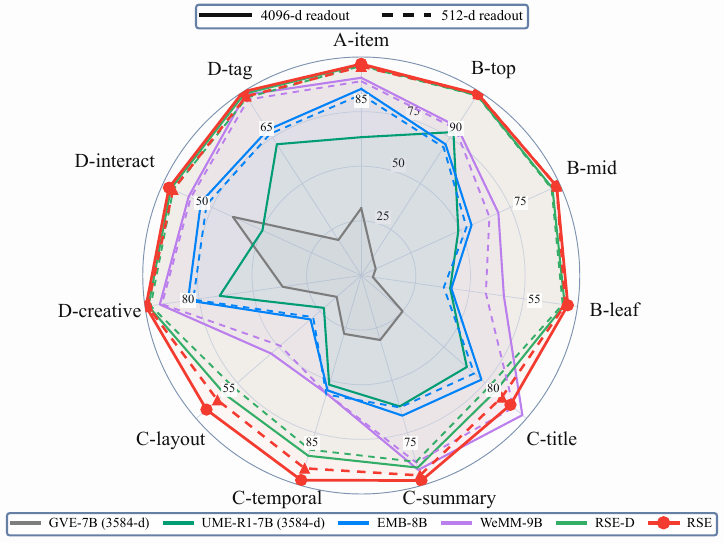}
\caption{R@1 across the eleven \bench{} dimensions for the six model groups, at
$4096$-d (solid) and $512$-d (dashed); GVE-7B and UME-R1-7B have one $3584$-d readout.}
\label{fig:mrl}
\end{figure}

Serving reads the model at the $512$ width, so Fig.~\ref{fig:mrl} tests that operating
point against the full-width profile.
GVE-7B and UME-R1-7B expose no Matryoshka readout and stay out of this comparison.
Truncating \rsemrl{} from the $4096$ to the $512$ width moves mean R@1 from $70.05$ to $68.30$
for one eighth of the vector storage, where EMB-8B and WeMM-9B lose $1.62$ and $2.11$ points
under the same change. The paired traces show the retained quality is not confined to
one dimension, and \rsemrl{} at $512$-d stays $2.58$ points above \eavd{} at the
same width. One trained model thus covers both budgets, keeping $97.5\%$ 
of its full-width mean R@1; the widths and frame budgets it is served at are swept in \textit{Supplementary Material~C}.

\subsection{Ablation Studies}
\label{sec:ablation}

Holding the corpus, backbone and training budget fixed, the four rows of
Tab.~\ref{tab:spine} attribute the gap between \eavd{} and \rsemrl{} step by step, each adding
one element to the row above: no chain at all for \eavd{}, a chain read at its end for \rses{},
the four routed stage snapshots of \S\ref{sec:pipeline} for \rsem{}, and the alignment of
\S\ref{sec:rl} for \rsemrl{}.
Generated reasoning contributes $1.65$
points, the largest of the three: the vector is read from a chain the model writes itself,
so the clip reaches the embedding as content already organized in words, not as an
aggregation of visual tokens. Routed snapshots add $1.23$ by replacing that readout with four
stage-level ones composed under the instruction, which is what makes task-specific detail
addressable at serving time. Retrieval-reward alignment contributes a
further $0.14$: the reward reinforces the rollouts whose chain surfaces the evidence that
ranks the target first, steering generation toward what the readout consumes.
All three increments hold at the $512$ width, and \textit{Supplementary Material~D} isolates
the reasoning step at one checkpoint.

\subsection{Flat versus Stage-Aligned Readout}
\label{sec:singlemulti}

\begin{figure}[t]
\centering
\includegraphics[width=\columnwidth]{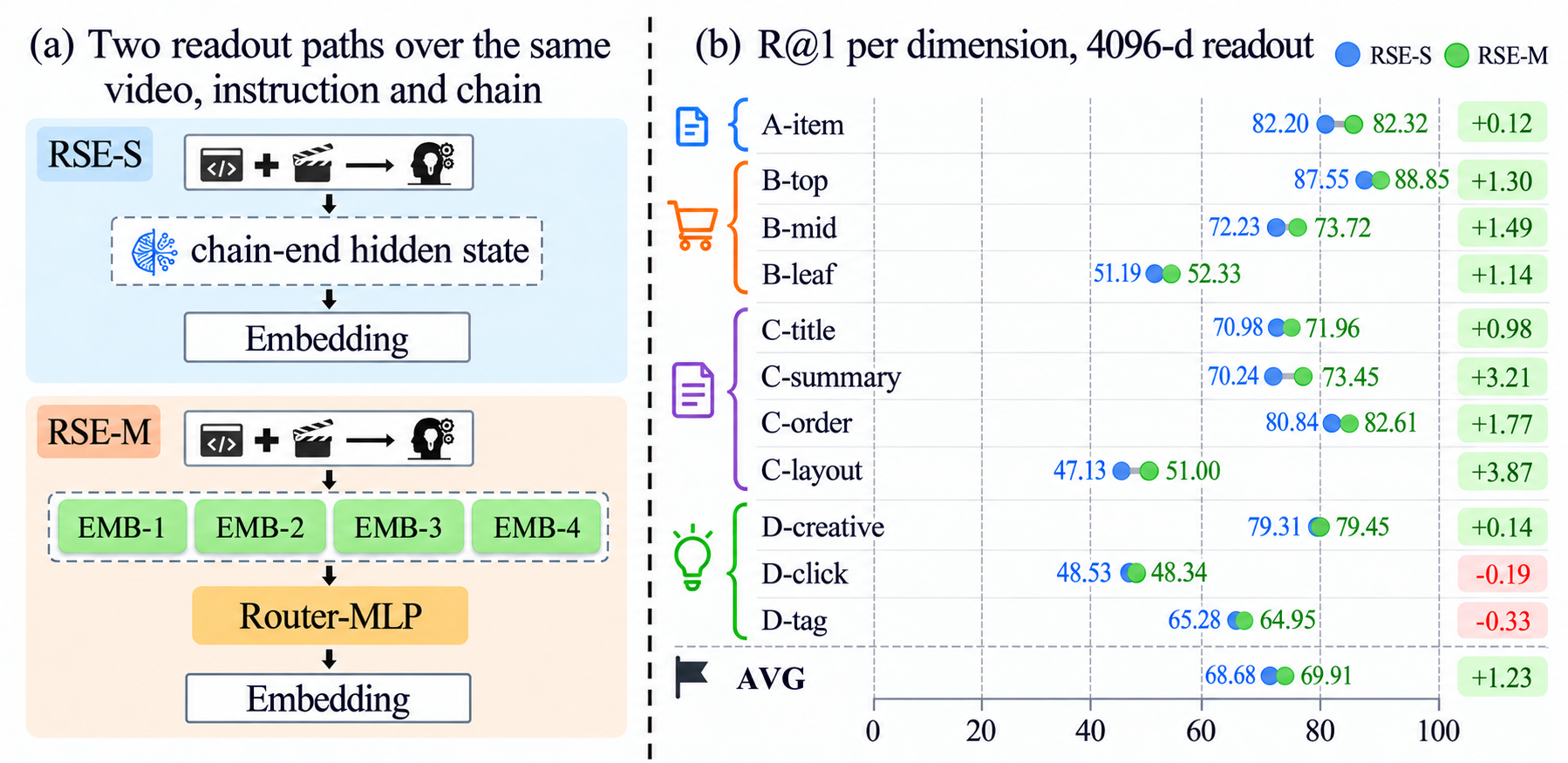}
\caption{(a) The two readouts: one vector at the chain end, or four stage snapshots composed
under the instruction. (b) R@1 (\%) per \bench{} dimension at $4096$-d for \rses{} and
\rsem{}.}
\label{fig:singlemulti}
\end{figure}

Reading each semantic level, not only the end of the chain, is what turns hierarchical ad
understanding into a retrievable representation. Tab.~\ref{tab:spine} tests this with two
configurations that differ in the readout alone, over one corpus, backbone and budget, and
Fig.~\ref{fig:singlemulti} breaks the comparison down by dimension. The stage-aligned readout
lifts mean R@1 by $1.23$ at the $4096$ width and $1.01$ at $512$, and the gain falls where the
chain settles its evidence early: axes B and C rise by $1.31$ and $2.46$ on average and C-layout
by $3.87$, while a vector read at the chain end reports the clip only as its consolidated
statement. At the full width it returns under half a point on D-interact and D-tag, whose targets the logs fix through user behavior
and searched tags rather than the clip. The layered evidence of an
advertisement is therefore lost at the readout, not at the corpus, and giving each level its own
readout recovers it without a second vector in the index.

\subsection{Instruction-Router Visualization}
\label{sec:router}

\begin{figure}[t]
\centering
\includegraphics[width=0.9\columnwidth]{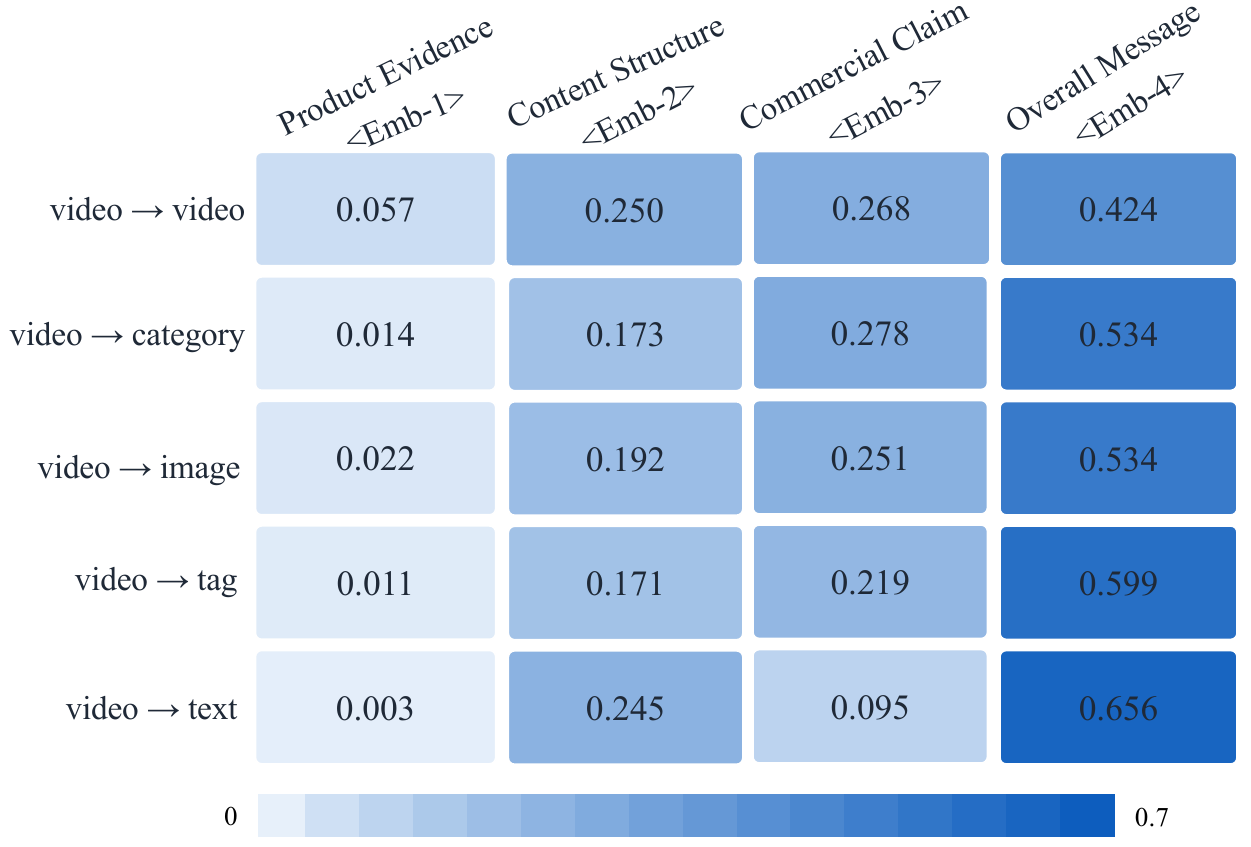}
\caption{Query-side router weights over the four stage snapshots, one row per
instruction group, named by its retrieval type.}
\label{fig:router}
\end{figure}

The router weights the four stage snapshots under the instruction and composes them into the
single vector an item is served with, which is what lets hierarchical understanding and a
stage-level readout coexist without a second vector in the index. Fig.~\ref{fig:router} shows
this weighting follows what each instruction asks of the ad. Video-to-video and video-to-image
are the two groups matched on imagery, and they are the two that lean on \emph{Product
Evidence}, $0.057$ and $0.022$, against $0.014$ or less on the three whose target is text.
Video-to-category names a branch of the product hierarchy, and \emph{Commercial
Claim}---the level where the chain states what the ad argues the product is for---carries more
weight there than anywhere else. Video-to-text states the ad as a whole, so \emph{Overall
Message} takes $0.656$ of its composition and \emph{Product Evidence} only $0.003$. Each group
spends its composition where its instruction has to be answered, so one vector per item is
composed for the task at hand.

\subsection{Industrial Deployment}
\label{sec:deploy}

\ours{} serves search-tag retrieval in an industrial short-video
advertising system, where the tags a clip carries decide which queries its ad may answer, so
their relevance bounds both the exposure an ad wins and the precision of the traffic behind it.
Serving reads the $512$-d prefix of the same encoder over $16$ frames per video: the clip is
embedded once and its tags are reused by every query that matches them, so the model is paid
for at ingestion rather than on the search path. There it has gained $4.6\%$ relative search-tag HitRate at $K{=}5$, and in a one-week
online test on newly added tags its
videos draw $14.3\%$ more clicks; the full evaluation protocol underlying these offline and online results is detailed in \textit{Supplementary Material~E}.

\section{Conclusion}
\label{sec:conclusion}

In this paper, we presented \ours{}, a Reasoning-Snapshot Multi-Embedding framework for
e-commerce ad video retrieval, and \bench{}, which grades ad video as a retrieval object of its
own, spanning four capability axes, nine sub-tasks and eleven dimensions. \ours{} reads a
snapshot embedding at each boundary of its generated chain, gives each direct retrieval
supervision, and an instruction-only router merges them into the Uni-EMB an index holds under
routed snapshot training and retrieval-reward alignment. It leads all evaluated systems on
\bench{}, each gain isolated by matched ablations, and at its Matryoshka serving width it serves
search-tag retrieval in an industrial short-video ad system, improving offline HitRate and
online clicks.

\section*{LLM Usage Statement}
An LLM-based writing assistant was used to revise and polish this manuscript,
improving the readability of the text and the coherence of its argument. It was not involved
in the research itself, and the authors take full responsibility for the content of the paper.

{
    \small
    \bibliographystyle{ieeenat_fullname}
    \bibliography{main}
}

\clearpage
\setcounter{page}{1}
\maketitlesupplementary

\appendix
\counterwithin{table}{section}

The supplementary is in six parts, each of which supports one section of the body.

\begin{itemize}
\item[\textbf{\S\ref{suppl:bench}}] Benchmark construction: the filtering stages, the
train-to-evaluation split and the human audit, the three hard-negative strategies, and one example
pair per dimension (\S3).
\item[\textbf{\S\ref{suppl:metrics}}] Per-dimension results: R@1, R@5, R@10, R@20, R@50 and
MRR per dimension, tabulated separately at $4096$ and at the $512$ serving width
(\S5.2, \S5.3).
\item[\textbf{\S\ref{suppl:budget}}] Embedding width and frame budget: the two
widths \ours{} is trained at, and the frame sweep that fixes where each of the
two serving reductions is taken (\S5.3, \S5.7).
\item[\textbf{\S\ref{suppl:gendirect}}] Effect of the generated chain: the readout taken at
the end of the chain against the same checkpoint and forward pass taken before it (\S5.4).
\item[\textbf{\S\ref{suppl:deploy}}] Deployment protocol: replay pool and label window, metric
definitions, intervals, and the same replay with the spend cap removed (\S5.7).
\item[\textbf{\S\ref{suppl:example}}] Worked example of the progressive chain: one advertisement
read through its four stages, with the span each snapshot is taken from (\S4.3).
\end{itemize}

\setcounter{topnumber}{2}
\setcounter{dbltopnumber}{2}
\renewcommand{\topfraction}{0.92}
\renewcommand{\dbltopfraction}{0.92}
\renewcommand{\textfraction}{0.06}
\renewcommand{\floatpagefraction}{0.85}

\section{Benchmark Construction}
\label{suppl:bench}

\S3 summarizes the data sources, retrieval tasks and evaluation statistics.
This section details the preprocessing and candidate construction underlying those tasks.

\subsection{Quality Filtering of the Source Corpus}
\label{sec:construction}

Construction runs in two passes, and the order is set by cost rather than by severity: a
structured pass over the content records removes what no later step could use, and only
the remainder reaches model-based scoring. From roughly $63$M advertisements in the
operational log, the structured pass keeps clips that carry a usable title, a product
category and traffic of their own, and retains at most two videos per product so that a
single item cannot dominate a candidate pool; approximately $20$M clips survive. Each task
then oversamples five times the queries it needs, and the merged, de-duplicated selection
is approximately $4$M clips, which is the set the encoders run on. Scoring this subset
instead of the collected corpus lowers inference volume by about $93\%$ and processing time
from weeks to days on four accelerators, and encoder scores are computed once per video and
reused across tasks.

The model-based pass removes the creative forms that an advertising log tolerates but a
retrieval benchmark cannot. A clip is rejected when it cannot be decoded at a usable rate
or resolution (frame rate outside $[10,120]$, shorter side below $360$ pixels) or opens on
a black frame; when it is a slideshow, which adjacent-frame SSIM above $0.98$ on more than
seven-tenths of the sampled pairs indicates; when it is a product card rather than a video,
which the share of near-solid frames and of frames whose edge area covers more than
four-fifths of the picture detects; and when its DINOv3 complexity density falls below a
fixed cutoff, which separates creatives with real visual content from ones that merely
change background colour. Bounds are set per task rather than globally, and the
temporal-order task tightens the static criterion, because reordered shots are exactly what
an aggressive static filter would discard.

Beyond legibility, a pair has to be alignable. Each clip is scored against its linked
product image with \qwenemb{}, the general embedder compared in \S5.2, at a $512$-d readout, and the threshold is read off the observed distribution before it is fixed, so that
a pair the space cannot place together --- most often a mis-linked creative --- does not
become a positive. Evaluation is then separated from training by construction: within each
task the sampled clips are divided into eight parts for training, one for development and
one for the benchmark; D-creative is the exception, since its pair is fixed by the mounting rather
than by a held-out label, so it is divided four to one with no development part. The training pool
additionally drops any clip that appears as a
benchmark ground truth, together with duplicate uploads of the same clip. The pools these
steps produce are reported in Tab.~2 of the body and belong to construction, not to the
$81{,}954$ evaluation queries of \S3.

Human audit covers the parts of the corpus that the log does not already fix. The temporal
descriptions are written by a model rather than inherited, so a 500-sample draw of the
evaluation targets was read by hand and the set kept at a pass rate above $85\%$; the two behavior
tasks need no such reading, since the log fixes their positives --- the product a clip is mounted
on for D-creative, the clicks it drew for D-interact --- so the 500 pairs read by hand checked the
behavior-derived source that preceded that pairing. Filter thresholds were set from
the observed distributions together with the cases each threshold rejects.

\begin{figure*}[!t]
\centering
\includegraphics[width=0.82\textwidth]{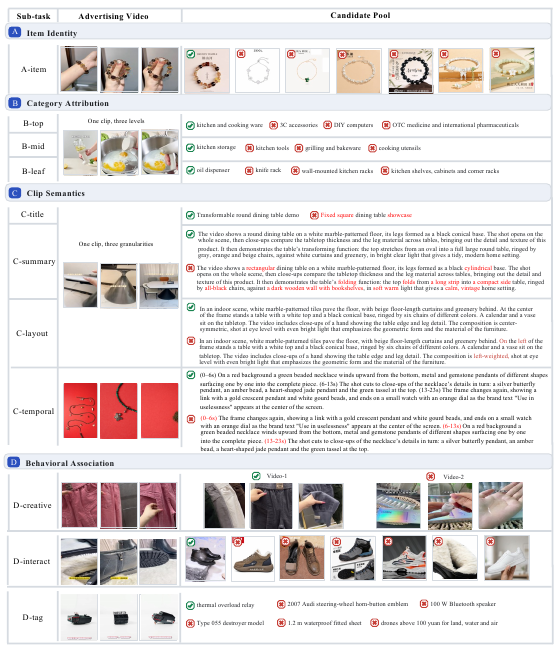}
\caption{One example per dimension of \bench{}: the left column is the query clip, three frames
sampled at even positions; the right column is its candidates, the target (check) beside the
distractors its rule builds (cross). Item Identity uses the six other products of the positive
image's leaf, which is the whole leaf; Category Attribution asks one clip at three levels with
three siblings each; Clip Semantics asks one clip at three caption granularities, the substituted
words marked in red, and one clip whose spans keep their timestamps and rotate; Behavioral
Association puts the other creative of the clip's own product (Video-1) beside a distractor video
(Video-2), each drawn as three frames under its own mark, and adds six unclicked same-category
images and five tags it does not carry. The candidates
shown are the ones this rule builds for that query, a selection from the pool whose size Tab.~2 of
the body gives, so their number and their difficulty carry no evaluation meaning. Text is
translated from the corpus's Chinese; one distractor's marketplace logo and coupon ladder are
covered, and no frame shown contains a face.}
\label{fig:examples}
\end{figure*}

\subsection{Hard-Negative Construction}
\label{sec:hardneg}

Three strategies construct task-specific distractors, each against the failure mode of its
own task: a description whose events are in the wrong order, a description that is plausible
but wrong about what is shown, and a candidate that is adjacent to the positive in the
category hierarchy without being it --- another product's image, a neighbouring video, or a
sibling category.

\emph{Temporal reordering} (C-temporal) is generated by rule rather than by a model, because a
paraphrased ordering error could not be told apart from a wording error. The ground-truth
description is segmented into at least three spans carrying the timestamps of the clip, and
each negative permutes the pairing between the span list and the description list by a
cyclic shift or by the full reversal, so the timestamps stay in place while the events they
claim no longer match them. Every wording in the negative is the positive's own, which makes
the counterfactual unambiguous, and the candidate is a description: the video is not
re-cut.

\emph{Caption substitution} (C-title, C-summary, C-layout) asks an instruction model,
Qwen3.6-27B, for five confusable alternatives to the ground-truth caption given the clip
and that caption. The elements it must alter come from a fixed list --- the object shown,
the action performed, the scene, and colour, count or material --- and the requirement is
two of them for a title and three for a summary or a layout description, so no fewer than
two salient elements change in any distractor. Copying is rejected by construction: an
output equal to the ground truth or differing from it by only one or two words is invalid,
a query keeps its distractors only when at least three alternatives survive, and any
survivor whose text similarity to the positive exceeds $0.97$ is dropped as a possible
false negative. For training, where three negatives accompany each query, the first slot is
a permuted description and the remaining slots are substitutions, so that an ordered
truncation still exposes the model to both kinds.

\emph{Similarity-based negative sampling} draws candidates that sit next to the positive in the
category hierarchy without being it. The rule covers the visual pools and the category pool alike.
For A-item the distractors are the main images of other products in the same leaf category
as the positive image, three of them sampled at random per query for training, and the global image
set fills the remainder whenever a category holds too few siblings. Evaluation is against the whole
image candidate pool of Tab.~2 of the body, so a leaf as small as the one of Fig.~\ref{fig:examples}
contributes all of its siblings and still leaves most of the pool unseen. For the three category
levels the pool is the category set itself, so the distractors are chosen level by
level: a query labeled at a leaf takes other leaves under the same second-level parent, a
query labeled at that parent takes its siblings under the same first-level parent, and the
query's own categories at all three levels are excluded, since the coarse label of the same
product is a correct answer rather than a negative. Each video is therefore expanded into
one sample per level it can support, with the level carried alongside it; an earlier
version fixed the distractors to sibling leaves whatever the labeled level, and the
mismatch between the two is what that change removed.

For D-creative the positive is the other creative the same product carries: an item with at least
two surviving clips gives one pair, its two top-ranked creatives by quality tier, duration and
traffic, the direction randomized. The distractors are the training split's ground-truth videos whose
first-level category also appears among the benchmark ones, benchmark ground truths excluded, kept
only where their own pair similarity lies inside $[0.3,0.9]$: too far apart is not one product, too
close is the same footage re-encoded. Evaluation scores each query against that whole pool of
Tab.~2 of the body, about five distractors per ground truth on average, so a query faces same- and
cross-category videos alike; training attaches three same-category negatives per query.
For D-interact the candidates are product images sampled in equal
quota per category with that category's own ground-truth image removed, the quota being
filled by a deterministic hash of the image reference rather than by a random draw so that
the pool reproduces exactly; the resulting pool runs to roughly half a million images. The
tag pool of D-tag requires no expansion: it is the de-duplicated set of tags the queries
themselves carry.

\subsection{Example Pairs}
\label{suppl:examples}

Fig.~\ref{fig:examples} gives one query and its targets for each of the eleven dimensions, taken
from the pools that Tab.~2 of the body reports. Each row carries the dimension, the targets the
instruction is scored against, and the distractors the rule of \S\ref{sec:hardneg} builds for them;
the query clip's frames are drawn once, at the head of the rows that share it. A candidate that is
itself a clip is drawn the same way, three frames under one mark. The rows are grouped
by the four axes, and two groups repeat a clip across their rows because that is how the corpus expands a sample rather than a convenience of
the figure: axis B reads one video at three levels of the category hierarchy, and three rows of axis C read
one video at three caption granularities. Read across, the eleven rows are what the benchmark asks
at the level of a single example: which item a clip shows, at which level of the category hierarchy it
belongs, what it says and in what order, and which second creative of its own product it matches,
which images it is reached by and which tags it carries.

\section{Per-Dimension Evaluation Results}
\label{suppl:metrics}

\begin{table*}[!ht]
\centering
\caption{Per-dimension results at the full readout of each system ($4096$, except $3584$ for UME-R1-7B), over all six metrics. The R@1 block is the per-dimension expansion of Tab.~3 of the body, with \rses{} and \rsem{} added. Within each metric block, best per column is \textbf{bold} and second best \underline{underlined} across the systems of this table; ties carry both marks. AVG is the unweighted mean over the eleven dimensions, so its row is not the mean of a column.}
\label{tab:suite_4096}
\scriptsize
\setlength{\tabcolsep}{3pt}
\begin{tabular*}{\textwidth}{@{\extracolsep{\fill}}llcccccccccccc@{}}
\toprule
System & Metric & A-item & B-top & B-mid & B-leaf & C-title & C-summary & C-temporal & C-layout & D-creative & D-interact & D-tag & AVG \\
\midrule
GVE-7B     & R@1   & 26.18 & 8.75 & 5.45 & 2.96 & 20.03 & 23.06 & 23.67 & 8.20 & 29.04 & 32.29 & 12.57 & 17.47 \\
           & R@5   & 47.27 & 10.73 & 8.06 & 4.34 & 42.99 & 59.07 & 56.88 & 35.89 & 42.65 & 53.17 & 30.80 & 35.62 \\
           & R@10  & 55.92 & 12.25 & 8.67 & 4.72 & 52.70 & 70.25 & 67.26 & 46.30 & 48.20 & 61.17 & 41.10 & 42.59 \\
           & R@20  & 64.49 & 28.15 & 9.77 & 5.10 & 61.77 & 79.29 & 75.73 & 56.07 & 54.06 & 69.04 & 51.75 & 50.47 \\
           & R@50  & 74.18 & 50.99 & 12.57 & 6.22 & 72.32 & 87.92 & 85.13 & 67.89 & 61.35 & 78.22 & 65.83 & 60.24 \\
           & MRR   & 0.3623 & 0.1195 & 0.0701 & 0.0371 & 0.3093 & 0.3864 & 0.3862 & 0.2036 & 0.3571 & 0.4217 & 0.2195 & 0.2612 \\
\midrule
UME-R1-7B  & R@1   & 53.81 & 70.22 & 36.62 & 22.61 & 51.16 & 46.83 & 44.28 & 12.44 & 52.38 & 24.86 & 46.42 & 41.97 \\
           & R@5   & 78.57 & 93.54 & 70.36 & 51.65 & 79.66 & 89.72 & 90.36 & 47.64 & 69.31 & 43.30 & 77.01 & 71.92 \\
           & R@10  & 85.70 & 96.96 & 81.72 & 65.28 & 87.12 & 95.11 & 94.81 & 59.54 & 74.07 & 51.42 & 85.58 & 79.76 \\
           & R@20  & 90.70 & 99.09 & 90.02 & 76.88 & 91.97 & 97.64 & 97.29 & 68.39 & 78.58 & 60.28 & 91.28 & 85.65 \\
           & R@50  & 95.25 & 99.90 & 95.58 & 89.58 & 96.59 & 99.01 & 98.95 & 77.70 & 84.35 & 71.27 & 95.88 & 91.28 \\
           & MRR   & 0.6493 & 0.8066 & 0.5139 & 0.3622 & 0.6377 & 0.6401 & 0.6371 & 0.2715 & 0.6030 & 0.3389 & 0.6002 & 0.5510 \\
\midrule
EMB-8B     & R@1   & 72.59 & 64.24 & 41.61 & 22.91 & 58.23 & 50.13 & 46.59 & 16.89 & 64.10 & 40.33 & 51.48 & 48.10 \\
           & R@5   & 90.62 & 95.12 & 76.91 & 54.05 & 85.16 & 92.80 & 89.53 & 67.98 & 79.35 & 65.73 & 81.71 & 79.91 \\
           & R@10  & 94.18 & 98.44 & 87.98 & 69.84 & 91.33 & 96.99 & 94.73 & 78.63 & 84.00 & 74.53 & 89.15 & 87.25 \\
           & R@20  & 96.76 & 99.64 & 95.72 & 84.53 & 95.29 & 98.67 & 97.28 & 85.50 & 87.98 & 81.76 & 93.70 & 92.44 \\
           & R@50  & 98.50 & 99.95 & 99.04 & 94.32 & 98.09 & 99.59 & 98.98 & 91.17 & 92.12 & 89.49 & 97.29 & 96.23 \\
           & MRR   & 0.8052 & 0.7764 & 0.5710 & 0.3782 & 0.7016 & 0.6757 & 0.6462 & 0.3720 & 0.7116 & 0.5206 & 0.6483 & 0.6188 \\
\midrule
WeMM-9B    & R@1   & 76.91 & 72.95 & 51.74 & 36.27 & \textbf{78.05} & 69.54 & 47.86 & 30.00 & 74.51 & 43.43 & 63.86 & 58.65 \\
           & R@5   & 93.06 & 97.44 & 84.78 & 72.23 & \textbf{96.15} & \textbf{99.47} & \textbf{98.71} & \textbf{84.86} & 87.43 & 68.86 & 92.76 & 88.70 \\
           & R@10  & 96.10 & 99.26 & 93.11 & 84.10 & \textbf{98.33} & \textbf{99.95} & \textbf{99.76} & \textbf{91.51} & 90.53 & 77.45 & 97.18 & 93.39 \\
           & R@20  & 97.78 & 99.78 & 97.39 & 92.64 & \textbf{99.36} & \textbf{100.00} & \textbf{99.92} & \textbf{94.74} & 92.92 & 83.73 & 98.65 & 96.08 \\
           & R@50  & 99.10 & \underline{99.98} & 99.63 & 97.92 & \textbf{99.83} & \textbf{100.00} & \textbf{99.99} & \textbf{97.49} & 95.57 & 90.70 & 99.59 & 98.16 \\
           & MRR   & 0.8407 & 0.8350 & 0.6593 & 0.5233 & \textbf{0.8601} & 0.8245 & 0.6907 & 0.5201 & 0.8054 & 0.5515 & 0.7640 & 0.7159 \\
\midrule
\eavd{}    & R@1   & 81.98 & \underline{88.32} & 72.15 & 51.74 & 64.88 & 68.72 & 73.11 & 45.55 & 78.73 & 47.88 & 64.29 & 67.03 \\
           & R@5   & 95.51 & 99.40 & \underline{96.38} & 84.65 & 89.55 & 95.75 & 96.43 & 79.70 & 90.37 & 73.81 & 92.92 & 90.41 \\
           & R@10  & 97.57 & \underline{99.86} & 98.64 & 92.32 & 94.60 & 98.41 & 98.51 & 86.76 & 92.98 & 81.48 & 96.96 & 94.37 \\
           & R@20  & 98.77 & \underline{99.93} & 99.57 & 96.32 & 97.38 & 99.37 & 99.33 & 91.37 & 94.73 & 88.12 & 98.69 & 96.69 \\
           & R@50  & 99.42 & \underline{99.98} & 99.87 & 99.22 & 99.23 & 99.88 & 99.81 & 95.49 & 96.96 & 93.58 & 99.57 & 98.46 \\
           & MRR   & 0.8799 & 0.9323 & 0.8260 & 0.6597 & 0.7577 & 0.8054 & 0.8329 & 0.6088 & 0.8396 & 0.5967 & 0.7657 & 0.7732 \\
\midrule
\rses{}    & R@1   & 82.20 & 87.55 & 72.23 & 51.19 & 70.98 & 70.24 & 80.84 & 47.13 & 79.31 & \textbf{48.53} & \textbf{65.28} & 68.68 \\
           & R@5   & 95.72 & 99.35 & 96.33 & \underline{85.23} & 92.36 & 95.78 & 97.86 & 81.19 & 91.10 & 74.19 & \textbf{93.30} & 91.13 \\
           & R@10  & 97.75 & 99.83 & 98.62 & 92.44 & 96.09 & 98.17 & 99.07 & 87.66 & 93.27 & 81.64 & \underline{97.21} & 94.70 \\
           & R@20  & \underline{98.89} & \textbf{99.95} & 99.71 & 96.63 & 98.42 & 99.33 & 99.60 & 92.04 & 95.29 & 87.92 & 98.77 & 96.96 \\
           & R@50  & 99.47 & \underline{99.98} & \textbf{99.97} & 99.02 & 99.60 & 99.85 & 99.91 & 96.10 & 97.16 & 93.85 & \underline{99.66} & 98.60 \\
           & MRR   & 0.8824 & 0.9282 & 0.8260 & 0.6593 & 0.8047 & 0.8144 & 0.8841 & 0.6219 & 0.8461 & \textbf{0.6020} & \textbf{0.7734} & 0.7857 \\
\midrule
\rsem{}    & R@1   & \textbf{82.32} & \textbf{88.85} & \underline{73.72} & \underline{52.33} & 71.96 & \textbf{73.45} & \underline{82.61} & \underline{51.00} & \underline{79.45} & 48.34 & 64.95 & \underline{69.91} \\
           & R@5   & \textbf{95.88} & \textbf{99.59} & \textbf{96.83} & \underline{85.23} & \underline{93.49} & \underline{96.98} & \underline{98.63} & 84.34 & \textbf{91.31} & \underline{74.45} & \underline{93.02} & \textbf{91.80} \\
           & R@10  & \underline{97.86} & \textbf{99.88} & \underline{98.96} & \textbf{92.83} & 96.62 & \underline{98.93} & 99.46 & 90.11 & \textbf{93.61} & \underline{82.22} & \textbf{97.23} & \underline{95.25} \\
           & R@20  & \textbf{98.96} & \textbf{99.95} & \textbf{99.79} & \underline{97.38} & \underline{98.65} & \underline{99.69} & 99.78 & 93.77 & \textbf{95.55} & \underline{88.36} & \underline{98.88} & \underline{97.34} \\
           & R@50  & \underline{99.52} & \underline{99.98} & \textbf{99.97} & \underline{99.45} & 99.63 & \underline{99.97} & \underline{99.95} & 96.89 & \textbf{97.31} & \textbf{94.06} & \textbf{99.67} & \underline{98.76} \\
           & MRR   & \textbf{0.8838} & \textbf{0.9371} & \textbf{0.8365} & \underline{0.6709} & 0.8144 & \textbf{0.8390} & \underline{0.8973} & \underline{0.6590} & \underline{0.8489} & 0.6009 & 0.7704 & \underline{0.7962} \\
\midrule
\rsemrl{}  & R@1   & \underline{82.28} & \textbf{88.85} & \textbf{73.74} & \textbf{52.53} & \underline{72.29} & \underline{73.35} & \textbf{82.97} & \textbf{51.55} & \textbf{79.63} & \underline{48.37} & \underline{64.99} & \textbf{70.05} \\
           & R@5   & \underline{95.85} & \underline{99.55} & \textbf{96.83} & \textbf{85.39} & 93.14 & 96.95 & 98.54 & \underline{84.54} & \underline{91.18} & \textbf{74.54} & 93.00 & \underline{91.77} \\
           & R@10  & \textbf{97.87} & \textbf{99.88} & \textbf{99.10} & \underline{92.79} & \underline{96.72} & 98.77 & \underline{99.52} & \underline{90.39} & \underline{93.51} & \textbf{82.31} & 97.18 & \textbf{95.28} \\
           & R@20  & \textbf{98.96} & \textbf{99.95} & \underline{99.76} & \textbf{97.41} & 98.62 & 99.64 & \underline{99.84} & \underline{93.99} & \underline{95.53} & \textbf{88.38} & \textbf{98.93} & \textbf{97.36} \\
           & R@50  & \textbf{99.54} & \textbf{100.00} & \underline{99.95} & \textbf{99.49} & \underline{99.71} & 99.94 & 99.94 & \underline{97.02} & \underline{97.29} & \underline{94.02} & \textbf{99.67} & \textbf{98.78} \\
           & MRR   & \underline{0.8836} & \underline{0.9370} & \underline{0.8364} & \textbf{0.6710} & \underline{0.8150} & \underline{0.8385} & \textbf{0.8993} & \textbf{0.6627} & \textbf{0.8496} & \underline{0.6017} & \underline{0.7705} & \textbf{0.7968} \\
\bottomrule
\end{tabular*}
\end{table*}

\begin{table*}[!ht]
\centering
\caption{Per-dimension results at the $512$-d serving width, same layout as Tab.~\ref{tab:suite_4096}. The remaining external systems are read at their own $512$ configuration; GVE-7B and UME-R1-7B are not run at this width, since neither exposes a Matryoshka readout.}
\label{tab:suite_512}
\scriptsize
\setlength{\tabcolsep}{3pt}
\begin{tabular*}{\textwidth}{@{\extracolsep{\fill}}llcccccccccccc@{}}
\toprule
System & Metric & A-item & B-top & B-mid & B-leaf & C-title & C-summary & C-temporal & C-layout & D-creative & D-interact & D-tag & AVG \\
\midrule
EMB-8B     & R@1   & 70.37 & 62.76 & 39.72 & 20.99 & 54.75 & 47.20 & 48.24 & 16.02 & 62.14 & 38.93 & 50.11 & 46.48 \\
           & R@5   & 89.15 & 93.68 & 74.28 & 53.00 & 82.58 & 90.90 & 90.43 & 64.02 & 77.78 & 63.21 & 79.58 & 78.06 \\
           & R@10  & 93.22 & 97.49 & 85.85 & 68.51 & 89.13 & 95.66 & 95.37 & 74.59 & 82.69 & 71.34 & 87.29 & 85.56 \\
           & R@20  & 96.05 & 99.40 & 94.23 & 82.73 & 93.86 & 98.03 & 97.50 & 81.79 & 86.88 & 78.60 & 92.44 & 91.05 \\
           & R@50  & 98.24 & 99.93 & 98.67 & 93.81 & 97.46 & 99.22 & 99.04 & 88.65 & 91.20 & 86.47 & 96.56 & 95.39 \\
           & MRR   & 0.7874 & 0.7588 & 0.5514 & 0.3597 & 0.6709 & 0.6505 & 0.6602 & 0.3520 & 0.6943 & 0.5013 & 0.6316 & 0.6016 \\
\midrule
WeMM-9B    & R@1   & 75.58 & 71.88 & 48.36 & 31.69 & \textbf{73.80} & 66.89 & 47.83 & 26.98 & 73.73 & 42.89 & 62.23 & 56.53 \\
           & R@5   & 92.72 & 97.10 & 81.56 & 67.80 & \textbf{94.63} & \textbf{99.00} & \textbf{98.20} & 79.93 & 87.04 & 68.31 & 91.82 & 87.10 \\
           & R@10  & 95.73 & 98.95 & 91.62 & 80.30 & \textbf{97.51} & \textbf{99.86} & \textbf{99.61} & \underline{87.35} & 90.20 & 76.78 & 96.46 & 92.22 \\
           & R@20  & 97.68 & 99.71 & 96.75 & 89.89 & \textbf{98.96} & \textbf{100.00} & \textbf{99.90} & 91.65 & 92.51 & 83.55 & 98.31 & 95.36 \\
           & R@50  & 99.03 & 99.93 & 99.33 & 96.98 & \textbf{99.69} & \textbf{100.00} & \textbf{99.97} & 95.31 & 95.45 & 90.66 & 99.42 & 97.80 \\
           & MRR   & 0.8312 & 0.8270 & 0.6293 & 0.4784 & \textbf{0.8291} & 0.8070 & 0.6881 & 0.4832 & 0.7987 & 0.5460 & 0.7494 & 0.6970 \\
\midrule
\eavd{}    & R@1   & \underline{81.54} & 88.13 & 71.83 & 51.23 & 62.02 & 66.65 & 70.64 & 42.76 & 77.90 & \underline{47.31} & 62.91 & 65.72 \\
           & R@5   & 95.17 & 99.38 & 95.96 & 83.98 & 87.64 & 94.88 & 95.49 & 76.86 & 89.92 & 72.82 & \underline{92.09} & 89.47 \\
           & R@10  & 97.51 & \underline{99.83} & 98.51 & 91.54 & 93.51 & 97.73 & 98.02 & 84.45 & 92.37 & 80.62 & \underline{96.62} & 93.70 \\
           & R@20  & 98.75 & \underline{99.93} & \underline{99.49} & 95.97 & 96.72 & 99.22 & 99.11 & 89.14 & 94.65 & \underline{87.42} & 98.37 & 96.25 \\
           & R@50  & 99.35 & \underline{99.95} & 99.87 & 98.98 & 98.96 & 99.77 & 99.76 & 94.23 & 96.61 & 93.20 & 99.50 & 98.20 \\
           & MRR   & \underline{0.8761} & 0.9310 & 0.8239 & 0.6560 & 0.7342 & 0.7902 & 0.8145 & 0.5802 & 0.8335 & \underline{0.5897} & 0.7550 & 0.7622 \\
\midrule
\rses{}    & R@1   & \textbf{81.64} & 87.31 & 72.36 & \underline{51.82} & 66.62 & 67.88 & 76.58 & 44.20 & 78.57 & 47.12 & \textbf{64.22} & 67.12 \\
           & R@5   & 95.38 & 99.40 & 96.01 & 84.80 & 90.40 & 94.80 & 96.71 & 77.96 & \textbf{90.55} & \underline{73.16} & \textbf{92.40} & 90.14 \\
           & R@10  & 97.42 & \textbf{99.88} & 98.51 & \underline{92.01} & 94.67 & 97.80 & 98.38 & 85.01 & 92.92 & 81.10 & \textbf{96.88} & 94.05 \\
           & R@20  & 98.65 & \textbf{99.95} & \textbf{99.52} & 96.20 & 97.55 & 99.14 & 99.35 & 90.25 & 94.59 & 87.22 & \textbf{98.60} & 96.46 \\
           & R@50  & \underline{99.38} & \textbf{100.00} & \textbf{99.95} & 98.98 & 99.20 & 99.77 & 99.79 & 94.79 & 96.73 & 93.09 & \textbf{99.61} & 98.30 \\
           & MRR   & \textbf{0.8772} & 0.9270 & 0.8263 & 0.6609 & 0.7702 & 0.7964 & 0.8546 & 0.5930 & 0.8390 & 0.5896 & \textbf{0.7642} & 0.7726 \\
\midrule
\rsem{}    & R@1   & 81.11 & \underline{88.92} & \textbf{73.93} & 51.59 & 67.71 & \underline{71.13} & \underline{77.95} & \underline{47.69} & \underline{78.88} & 46.90 & \underline{63.57} & \underline{68.13} \\
           & R@5   & \textbf{95.51} & \underline{99.52} & \underline{96.30} & \underline{85.08} & 91.14 & 95.94 & 97.61 & \textbf{81.21} & \underline{90.47} & 73.01 & 91.88 & \underline{90.70} \\
           & R@10  & \underline{97.58} & \textbf{99.88} & \underline{98.62} & \textbf{92.79} & \underline{95.43} & \underline{98.34} & 99.05 & 87.27 & \textbf{93.12} & \underline{81.11} & 96.49 & \underline{94.52} \\
           & R@20  & \underline{98.81} & \textbf{99.95} & \underline{99.49} & \textbf{97.10} & 97.87 & \underline{99.33} & 99.59 & \underline{91.76} & \underline{94.96} & 87.31 & 98.50 & \underline{96.79} \\
           & R@50  & \textbf{99.44} & \textbf{100.00} & \underline{99.92} & \underline{99.29} & 99.34 & \underline{99.87} & \underline{99.91} & \underline{95.66} & \underline{96.78} & \textbf{93.28} & \underline{99.58} & \underline{98.46} \\
           & MRR   & 0.8748 & \underline{0.9372} & \textbf{0.8361} & \underline{0.6643} & 0.7795 & \underline{0.8212} & \underline{0.8652} & \underline{0.6270} & \textbf{0.8418} & 0.5876 & \underline{0.7582} & \underline{0.7812} \\
\midrule
\rsemrl{}  & R@1   & 81.30 & \textbf{88.97} & \underline{73.77} & \textbf{51.86} & \underline{68.09} & \textbf{71.52} & \textbf{78.18} & \textbf{47.90} & \textbf{79.02} & \textbf{47.32} & 63.33 & \textbf{68.30} \\
           & R@5   & \underline{95.42} & \textbf{99.55} & \textbf{96.36} & \textbf{85.12} & \underline{91.16} & \underline{96.08} & \underline{97.80} & \underline{81.17} & 90.37 & \textbf{73.25} & 91.84 & \textbf{90.74} \\
           & R@10  & \textbf{97.63} & \textbf{99.88} & \textbf{98.72} & \textbf{92.79} & \underline{95.43} & \underline{98.34} & \underline{99.08} & \textbf{87.60} & \underline{93.02} & \textbf{81.22} & 96.56 & \textbf{94.57} \\
           & R@20  & \textbf{98.82} & \textbf{99.95} & \underline{99.49} & \underline{96.91} & \underline{97.92} & 99.32 & \underline{99.62} & \textbf{91.94} & \textbf{95.04} & \textbf{87.44} & \underline{98.52} & \textbf{96.82} \\
           & R@50  & \textbf{99.44} & \textbf{100.00} & \underline{99.92} & \textbf{99.37} & \underline{99.37} & 99.86 & 99.89 & \textbf{95.86} & \textbf{96.84} & \underline{93.27} & 99.55 & \textbf{98.49} \\
           & MRR   & 0.8754 & \textbf{0.9378} & \underline{0.8347} & \textbf{0.6658} & \underline{0.7826} & \textbf{0.8237} & \textbf{0.8678} & \textbf{0.6284} & \underline{0.8417} & \textbf{0.5905} & 0.7565 & \textbf{0.7823} \\
\bottomrule
\end{tabular*}
\end{table*}

Tab.~3 of the body reports R@1, R@5 and R@10 at the full readout for the six systems it
compares. These tables carry the same evaluation to its full depth: the two ablated readouts
join the comparison, the cutoffs extend through R@20 and R@50 with MRR, and the whole set
repeats at the $512$-d width that serving uses. UME-R1-7B is kept at its native $3584$ width, where it generates a chain for every candidate as well as for the query,
and it drops out of the second table because it exposes no Matryoshka readout. Emphasis is computed
within a table, so a mark records the best system at that width and at that metric rather than at
either. Read as a whole, they say that the staged design and not its budget is what separates
our configurations from the rest: \rsemrl{} exceeds the strongest external system by
nearly a fifth in relative R@1 at full width and by slightly more at the serving width, where
it also holds the highest average on every metric.

The four configurations of ours are one progression rather than four alternatives, and each step
earns its place in it. Generating the chain before reading a vector is the largest of the three
steps, worth about $2.5\%$ in relative R@1 at full width, and it spends almost all
of that where a clip has to be read as a message: the Clip Semantics axis gains more than
four points while Item Identity is flat and the Behavioral Association axis under one.
The stage-aligned readout contributes a further $1.8\%$, and its effect sits where a vector read
at the chain end has already folded the clip into its consolidated statement --- layout-level and summary-level judgments and, less
strongly, the middle level of the hierarchy --- which is the behavior four snapshots are meant to induce
rather than a general lift. Alignment against the retrieval reward is the smallest of the
three, some $0.2\%$, and the least expensive, since it scores pairs the corpus already
provides. Each rollout is embedded by the same model that wrote it, under the weights being
updated, so the step moves generation and readout together instead of adding a further
representation objective; its gain is correspondingly narrow --- the Clip Semantics
axis leads at either width, and at the serving width the largest single-dimension gain is
$0.42$ on D-interact. The four configurations
keep the same order at both widths, so the conclusion does not depend on the serving budget.

At the full width the stage-aligned readout loses ground where its design predicts, on the two
dimensions whose positives are behavior rather than content and which no stage of a chain can
settle from the clip, D-interact by $0.19$ and D-tag by $0.33$. At the serving width four
dimensions lose, none by more than $0.65$. In both cases the costs stay well below the gains that
arrive with them and reverse none of the ordering above. One dimension stays outside our ordering
at both widths: the title-level task, where the newest backbone is roughly $8\%$ ahead in
relative R@1, a concession the body makes rather than one it qualifies here. MedianRank is not
tabulated because it saturates: at the full width its value for \rsemrl{} is $1$ on ten of the
eleven dimensions, so the statistic separates the external systems from ours but not our four
configurations among themselves.

\section{Embedding Width and Frame Budget}
\label{suppl:budget}

Two budgets decide what retrieval is served: the width $d$ of the vector the index
stores, and the number of frames a clip is encoded from. Which widths exist is
fixed by the Matryoshka training of \S4.5, since \ours{} is trained at $d{=}512$ and $d{=}4096$ and at no
intermediate value, so the two operating points of \S5.3 are the whole Matryoshka curve
rather than a sample of it. Narrowing from $4096$ to $512$ costs \ours{} $1.75$ points of mean
R@1, against $1.31$ for \eavd{}, $1.62$ for EMB-8B and $2.11$ for WeMM-9B, each difference taken
before rounding as in the body's ablation table: the served width keeps $97.5\%$ of its full-width mean and still exceeds every external system
at its own full width. The reduction is taken from geometry the model already provides, at
serving time and without re-encoding the corpus, which is why it is the cheaper of the two.
GVE-7B and UME-R1-7B are outside this comparison, as \S5.3 says of them: neither exposes a
Matryoshka readout, so neither has a $512$-d profile to trace and neither appears in
Tab.~\ref{tab:suite_512}.

The frame budget is measured on \eavd{} because it is the one configuration where its effect
is attributable. In a generative configuration the frame count changes two things at once, the
visual tokens the encoder receives and the chain the model writes from them, so what the budget
costs the served vector cannot be separated there from what it costs the chain;
\eavd{} generates nothing, so its frames enter the vector through the visual pathway alone.
Read there (Tab.~\ref{tab:frames}), $64$ frames gain $0.99$ of mean R@1 over $16$ at either
width, and the gain falls where a target depends on the sequence of a clip or on the
variety of what it shows: C-temporal takes $+2.38$ and D-creative $+2.19$ at the served
width, C-layout takes $0.12$ at the full one and nothing at the served one, and B-mid
is the single dimension that prefers the smaller budget, by $0.08$. No remaining dimension
gains more than $1.6$.

\begin{table}[!bt]
\centering
\caption{Recall@1 (\%) of \eavd{}, the discriminative control, read at $64$ and at $16$ frames per video at either embedding width, over the eleven dimensions. The $64$-frame columns are the \eavd{} row of Tab.~\ref{tab:suite_4096} and Tab.~\ref{tab:suite_512}. AVG is the unweighted mean over the dimensions, so its row is not the mean of a column. The last two columns give the gain of $64$ frames over $16$ at the same width, read off the displayed values.}
\label{tab:frames}
\small
\setlength{\tabcolsep}{3pt}
\begin{tabular*}{\columnwidth}{@{\extracolsep{\fill}}lcccccc@{}}
\toprule
 & \multicolumn{2}{c}{$64$ frames} & \multicolumn{2}{c}{$16$ frames} & \multicolumn{2}{c}{\shortstack{gain}} \\
Width & $4096$ & $512$ & $4096$ & $512$ & $4096$ & $512$ \\
\midrule
A-item             & 81.98 & 81.54 & 80.80 & 80.03 & $+1.18$ & $+1.51$ \\
B-top              & 88.32 & 88.13 & 87.79 & 87.53 & $+0.53$ & $+0.60$ \\
B-mid              & 72.15 & 71.83 & 71.72 & 71.91 & $+0.43$ & $-0.08$ \\
B-leaf             & 51.74 & 51.23 & 50.88 & 50.57 & $+0.86$ & $+0.66$ \\
C-title            & 64.88 & 62.02 & 63.92 & 61.00 & $+0.96$ & $+1.02$ \\
C-summary          & 68.72 & 66.65 & 67.99 & 65.75 & $+0.73$ & $+0.90$ \\
C-temporal            & 73.11 & 70.64 & 70.80 & 68.26 & $+2.31$ & $+2.38$ \\
C-layout           & 45.55 & 42.76 & 45.43 & 42.76 & $+0.12$ & $0.00$ \\
D-creative         & 78.73 & 77.90 & 76.73 & 75.71 & $+2.00$ & $+2.19$ \\
D-interact            & 47.88 & 47.31 & 47.34 & 46.74 & $+0.54$ & $+0.57$ \\
D-tag              & 64.29 & 62.91 & 62.99 & 61.81 & $+1.30$ & $+1.10$ \\
\midrule
\textbf{AVG}       & 67.03 & 65.72 & 66.04 & 64.73 & $+0.99$ & $+0.99$ \\
\bottomrule
\end{tabular*}
\end{table}

Together the two measurements give the serving configuration its order of reduction.
Width comes first, since the Matryoshka training absorbs it: the $512$-d vector gives up
under two points and remains above every external system at its own full width (Tab.~3 of the
body). Frames come second, since their cost is concentrated rather than uniform: reading a clip
from a quarter of the frames gives up about a point on average, the temporal and creative
dimensions giving up more than twice that and no other dimension as much as $1.6$. \S5.7
therefore serves the $512$ width read from $16$ frames, where the frame reduction by itself costs
search-tag retrieval $1.10$ points of benchmark R@1 in the control's sweep, and saves
about two thirds of the video-side inference cost.

\section{Effect of the Generated Chain}
\label{suppl:gendirect}

The body gives generated reasoning the largest of its three ablation steps (\S5.4), and there
the two rows that differ by that step are trained separately, so the increment carries the
chain together with the training regime that introduces it. The measurement below holds that
regime fixed and varies one thing instead, the position at which the vector is read within one
checkpoint and one forward pass. It prices the chain itself, and the price is positive at both
widths.

The test requires a configuration with exactly one readout position, since moving that position
is the manipulation, and \rses{} is the only configuration of this design that has one. \rsem{}
and \ours{} compose four stage snapshots into the vector they serve, so reading them before the
chain is not another position but the absence of the composition, which is a different model
from a different training run; \eavd{} in turn generates nothing and so has no chain to read
after. Within \rses{} the two readings share checkpoint, forward pass, corpus, instruction and
frame budget, and differ in the hidden state that is pooled alone. Pooling it at the end of the
chain rather than before it gains $1.06$ points of mean R@1 at the $4096$ width and $1.38$ at
$512$ (Tab.~\ref{tab:gendirect}), and the gain sits where the framework predicts: C-title takes
$+3.30$, C-summary $+3.11$ and C-layout $+2.46$ at the full width, and the four largest gains at
either width are all on the Clip Semantics axis. A clip that is put into words before its
vector is
taken therefore carries more of what it says.

\begin{table}[!bt]
\centering
\caption{Recall@1 (\%) of \rses{} read at the end of the generated chain against the same checkpoint and the same forward pass read before the chain, at either embedding width. Only the pooling position differs, so the two groups share chain, corpus, backbone and budget; the $4096$-d chain-end column is the \rses{} row of Tab.~\ref{tab:suite_4096}. The last two columns give the gain of reading after the chain over reading before it at the same width.}
\label{tab:gendirect}
\small
\setlength{\tabcolsep}{3pt}
\begin{tabular*}{\columnwidth}{@{\extracolsep{\fill}}lcccccc@{}}
\toprule
 & \multicolumn{2}{c}{chain end} & \multicolumn{2}{c}{before chain} & \multicolumn{2}{c}{\shortstack{gain}} \\
Dimension & $4096$ & $512$ & $4096$ & $512$ & $4096$ & $512$ \\
\midrule
A-item             & 82.20 & 81.64 & 82.11 & 81.31 & $+0.09$ & $+0.33$ \\
B-top              & 87.55 & 87.31 & 87.27 & 87.46 & $+0.28$ & $-0.15$ \\
B-mid              & 72.23 & 72.36 & 71.72 & 71.51 & $+0.51$ & $+0.85$ \\
B-leaf             & 51.19 & 51.82 & 50.72 & 50.92 & $+0.47$ & $+0.90$ \\
C-title            & 70.98 & 66.62 & 67.68 & 63.06 & $+3.30$ & $+3.56$ \\
C-summary          & 70.24 & 67.88 & 67.13 & 63.78 & $+3.11$ & $+4.10$ \\
C-temporal            & 80.84 & 76.58 & 80.13 & 74.97 & $+0.71$ & $+1.61$ \\
C-layout           & 47.13 & 44.20 & 44.67 & 41.20 & $+2.46$ & $+3.00$ \\
D-creative         & 79.31 & 78.57 & 79.22 & 78.31 & $+0.09$ & $+0.26$ \\
D-interact            & 48.53 & 47.12 & 48.33 & 47.01 & $+0.20$ & $+0.11$ \\
D-tag              & 65.28 & 64.22 & 64.88 & 63.56 & $+0.40$ & $+0.66$ \\
\midrule
\textbf{AVG}       & 68.68 & 67.12 & 67.62 & 65.74 & $+1.06$ & $+1.38$ \\
\bottomrule
\end{tabular*}
\end{table}

\begin{figure*}[!t]
\centering
\includegraphics[width=\textwidth]{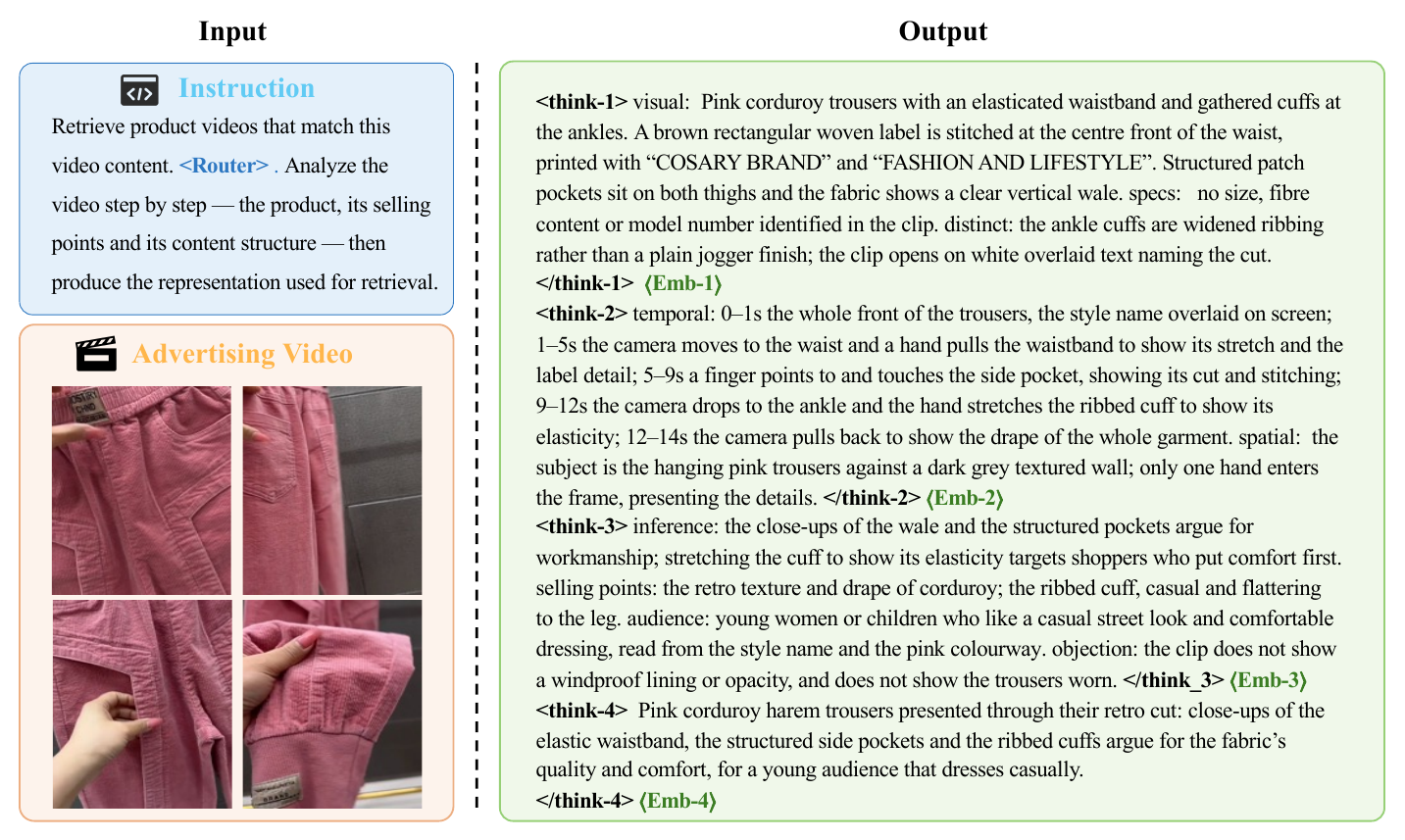}
\caption{One query: the input it is served on the left, the chain it writes on the right. The
closing clause of the instruction asks the model to reason before any vector is taken, and
\texttt{<Router>} marks where the router reads, the last token of the instruction. Each span the
model writes carries the snapshot taken from it: \tagg{Emb-1} at Product Evidence, \tagg{Emb-2} at
Content Structure, \tagg{Emb-3} at Commercial Claim, and \tagg{Emb-4} at the closing Overall
Message; which of the four the served vector draws from is what the instruction decides, through
the composition weights of Fig.~5 of the body.}
\label{fig:example}
\end{figure*}

\section{Deployment Evaluation Protocol}
\label{suppl:deploy}

A video ad reaches a user search only if it carries that query as a tag, and the tags are attached
by retrieval rather than by hand. Search words and clips live in one embedding space: when a clip
enters the index its chain is written and its vector stored, and the words it retrieves above a
similarity floor are attached to it, within a quota of fifteen trending words and five content
words. The ad is then eligible for whatever search matches a word it carries, so the model makes
this judgment once per clip rather than once per query, and those words bound both the exposure an
advertisement receives and the precision of the traffic behind it.

\begin{table}[!bt]
\centering
\caption{Search-tag HitRate gained by \ours{} over the production retriever it replaced, at three
cutoffs and on two inventories of the same replay pool. The $K{=}5$ entry of the lower block is
the figure quoted in \S5.7 and in the abstract.}
\label{tab:deploy}
\small
\setlength{\tabcolsep}{4pt}
\begin{tabular*}{\columnwidth}{@{\extracolsep{\fill}}lrrr@{}}
\toprule
 & \multicolumn{3}{c}{HitRate gain (\%)} \\
Inventory & $K{=}5$ & $K{=}10$ & $K{=}15$ \\
\midrule
Head, spend-capped & $5.1$ & $3.1$ & $2.3$ \\
Full eligible & $4.6$ & $2.6$ & $1.3$ \\
\bottomrule
\end{tabular*}
\end{table}

Serving reads the $512$-d prefix of the same encoder over $16$ frames, which is the
cheaper end of the two budgets measured in \S\ref{suppl:budget}: the stored vector is an eighth of
the full-width one, and the smaller frame budget cuts the video side of inference to about a third.
Both readings below were collected on that configuration and are scored on production clicks
rather than on \bench{}, so they are a different quantity from the benchmark sweeps of
\S\ref{suppl:budget}.

\paragraph{Offline replay.} The ground truth is the clicks users already made. For each
advertisement the positive tags are the search words under which it was clicked in the seven days
ending the day before a candidate snapshot, the snapshot day itself contributing candidates only,
so no label postdates the candidates scored against it. HitRate@$K$ is the share of advertisements
with at least one clicked tag whose retrieved top-$K$ contains one of them, and Recall@$K$ how many
of them are recovered; an advertisement with no label is left out of both rather than counted as a
miss. Both systems run over one shared pool, advertisements ranked by spend over those same seven
days with a fixed number kept per arm and one video chosen deterministically per advertisement, so
each comparison pairs an advertisement with itself under identical candidates, and the new
retriever never falls back on the old one where it returns nothing. Tab.~\ref{tab:deploy} reports
the outcome: the gain is largest where a tag can still win an exposure and narrows as the cutoff
widens, and it holds on the spend-capped head inventory as well as on the wider one the served
traffic reaches. Intervals are the mean paired difference per campaign at the $95\%$ level,
$\pm1.96$ standard errors clustered by campaign, with a positive lower bound at every cutoff on
both inventories, so what the replay measures is a better ordering of the tag list rather than a
wider net.

\paragraph{Online test.} A word enters the offline labels only if it had already been served and
clicked, so a tag this retriever attaches that no user had been shown before cannot be credited
there, and the online reading covers exactly that subset. Over one week the comparison is
restricted to the words each system newly attaches, since outside them the two agree, and on those
tags the videos served draw $14.3\%$ more clicks. Candidate coverage, the share of the pool that
receives any tag at all, is carried beside both readings as a guardrail and moves by under one
point, rising on the head inventory and falling on the wider one. The two readings together
support better relevance for this serving configuration over the inventory they cover, and neither
is a claim that every stratum improves.

\section{Worked Example of the Progressive Chain}
\label{suppl:example}

Fig.~\ref{fig:example} gives one advertisement as the model is given it: the clip, the instruction
it is served with, and the chain the model writes before any vector is taken. The output is real, translated from Chinese, and the closing clause of the instruction is
rendered the same way since it too is served in Chinese. The clip is the one the
D-creative row of Fig.~\ref{fig:examples} shows, and the instruction is the one that clip was
retrieved under.

\end{document}